\documentclass[aip,pof,preprint,amsmath,amssymb,superscriptaddress,longbibliography]{revtex4-1}

\usepackage{graphicx}
\usepackage{amsmath,amssymb,amsfonts}
\usepackage{bm}
\usepackage{siunitx}
\usepackage{textcomp}
\usepackage{booktabs}
\usepackage[colorlinks=true,linkcolor=blue,citecolor=blue,urlcolor=blue]{hyperref}

\begin{document}

\title{Controlled generation of prescribed shear rosettes in a lambda microfluidic device}

\author{Suyog Mahulkar}
\affiliation{Department of Mechanical Engineering, Indian Institute of Science, Bengaluru, 560012, Karnataka, India}

\author{Vamsi Krishna Chinta}
\affiliation{TCS Research, Tata Consultancy Services, Pune, 411057, Maharashtra, India}

\author{Namrata Gundiah}
\email{namrata@iisc.ac.in}
\affiliation{Department of Mechanical Engineering, Indian Institute of Science, Bengaluru, 560012, Karnataka, India}

\author{Jaywant H. Arakeri}
\email{jaywant@iisc.ac.in}
\affiliation{Department of Mechanical Engineering, Indian Institute of Science, Bengaluru, 560012, Karnataka, India}

%\date{\today}

\begin{abstract}
Wall shear stress (WSS) experienced by the arterial endothelium temporally varies in both magnitude and direction, particularly in curved and branching regions. Its variation is captured  locally by the shear rosette, a polar representation of WSS over one cycle. However, reproducing prescribed biaxial shear rosettes \textit{in vitro} remains challenging. We present a lambda-shaped microfluidic device with two inlets and one outlet, with the centroid serving as the test location (TL). An analytical model, based on the superposition of inlet streams and a quasi-steady relation between centroidal velocity and WSS, determines the inlet velocity waveforms required to produce a prescribed shear rosette at the TL. Three-dimensional viscous simulations show close agreement between prescribed and computed rosettes for circular, elliptical, and complex physiological profiles. The computed flow fields enable two complementary cell-response studies: one under prescribed WSS at the TL, and a second assessing spatially varying WSS at other device locations. The anisotropy ratio quantifies the biaxial spread of the rosettes, showing greater biaxiality near the centroid and nearly uniaxial values toward the device inlets. Geometric scaling analysis shows that the predicted inlet velocities can be directly applied to geometrically similar devices of different sizes because the shear rosette remains unchanged at corresponding normalized locations. The normalized anisotropy profile can be used to select the device size for a prescribed cell count under a specified shear rosette condition. Thus, the device provides a simple and predictive platform for generating controlled, time-varying biaxial shear and reproducing both idealized and physiologically relevant WSS histories.
\end{abstract}

%\keywords{Microfluidics, wall shear stress, biaxial shear, shear rosette, arterial hemodynamics}

\maketitle

\section{Introduction}
	\label{sec:introduction}
	Wall shear stress (WSS), exerted by blood flow on endothelial cells, plays an important role in vascular health and disease ~\citep{Cheng2025,Doshi2026}. Relatively straight arterial regions typically experience pulsatile but predominantly unidirectional WSS of approximately $1.5~\mathrm{Pa}$, which supports normal endothelial function~\citep{Cheng2025}. In contrast, oscillatory WSS of approximately $\pm 0.4~\mathrm{Pa}$ at curvatures, stenoses, and bifurcations can promote endothelial dysfunction and atherosclerosis~\citep{Cheng2025}. Low WSS can increase thrombotic risk, while high WSS is associated with cerebral aneurysm initiation~\citep{Cheng2025}. A detailed discussion of the effects of curvature and flow unsteadiness on the WSS components in a curved pipe is given by \citet{Krishna2017}. Several metrics have been used to characterize these WSS variations~\citep{Doshi2026}. A comprehensive way to describe WSS at any point in the geometry is through a shear rosette, defined as the polar plot of the WSS vector over one cycle~\citep{Krishna2020,Peiffer2013}. The rosette provides a compact and pictorial description of the local shear environment and highlights directional changes and reversals. One measure of biaxiality of the WSS is the anisotropy ratio ($AR$), a hemodynamic metric defined by \citet{Krishna2020} as the ratio of the minor to the major principal-axis length of the shear rosette; the $AR$ hence represents the extent of shear variation in two orthogonal directions. They showed that shear rosettes were predominantly uniaxial in a relatively straight arterial section, whereas they were biaxial in a curved region, where WSS varied considerably in magnitude and direction. To investigate cellular responses under physiologically relevant shear environments \textit{in vitro}, it is essential to reproduce these time-varying, biaxial shear conditions in a controlled manner.\par
	
	Several in vitro methods have been developed to generate controlled WSS environments. The available literature can be broadly classified into four categories: one, orbital-shaker systems; two, cone-and-plate systems; three, parallel-plate flow chambers; and four, microfluidic devices. In the orbital-shaker method, cells are cultured in a rotating well where the orbital motion of the fluid generates spatially varying and oscillatory WSS fields \citep{Dardik2005}. Subsequent studies showed substantial differences in the shear environment between the center and well periphery~\citep{Potter2011}. Further studies characterized the variation in shear magnitude and direction across the well~\citep{Filipovic2016}. Alpresa et al.~\cite{Alpresa2018a,Alpresa2018b} investigated free-surface flow regimes and extended the classical Stokes solution to better predict spatial variations in WSS. Engineering strategies were also proposed to better isolate shear regions with distinct profiles~\citep{Fernandes2022}. A detailed review of the orbital-shaker methodology is provided by \citet{Warboys2019}. In cone-and-plate systems, shear is generated by rotating a cone over a stationary plate, providing controlled shear stress on cultured cells. These systems can generate steady laminar shear~\citep{Dewey1981}, as well as pulsatile and oscillatory waveforms~\citep{Blackman2002}; however, the WSS field remains predominantly unidirectional~\citep{Buschmann2005,Franzoni2016}. Parallel-plate flow chambers provide well-defined laminar shear over endothelial monolayers, while modified channel geometries can generate controlled WSS gradients \citep{Usami1993,Lu2014}. Other studies introduced circular obstacles and protruding baffles into the flow path to create recirculating disturbed-flow regions and local shear reversal~\citep{Balaguru2016,Sedlak2020,Fallon2021}. Microfluidic devices enable controlled flow conditions through inlet programming and channel design, and can generate oscillatory shear environments \citep{Shao2009}. Subsequent studies developed platforms for controlled uni- and bidirectional flows \citep{Zheng2017}, and generated multiple shear levels and shear gradients within a single device \citep{Sonmez2020}. Some studies also focused on practical improvements, such as compact pumping systems \citep{Mohammed2019} and pumpless microfluidic platforms \citep{Chen2020}. Advances in microfluidics are also reflected in organ-on-chip approaches for mechanobiology studies \citep{Ingber2022}. A detailed review of microfluidic shear systems is given in \citet{Meng2022}. However, direct and precise control of biaxial WSS variation in a local region is not readily achieved in in vitro platforms, making it difficult to reproduce a desired shear rosette with time-varying biaxial shear profiles. \par
	
	In this present paper, we describe the development of a microfluidic platform that allows the generation of any prescribed WSS rosette at a designated test location (TL). The generated shear rosettes enable precise time-resolved control over both the magnitude and direction of WSS, a capability that has not been demonstrated in conventional in vitro flow systems. We develop a mathematical model to predict the time-varying inlet velocity waveforms required to generate complex and physiologically reported shear rosettes in disturbed flow regions, and validate these predictions using three-dimensional numerical simulations. We further establish a geometric scaling analysis to select device dimensions for different experimental applications. Beyond the TL, the device provides spatially varying, yet precisely characterized shear rosettes, enabling studies of endothelial-cell responses across distinctly different flow milieus. This in vitro platform supports downstream immunofluorescence and RNA sequencing analyses to systematically characterize the mechanobiological responses of endothelial cells to specific flow conditions.\par
	
	The paper is organized as follows. Section~\ref{sec:model} describes the device configuration and presents the mathematical model for predicting the inlet velocities required to produce a prescribed shear rosette. Section~\ref{sec:numerical_method} describes the numerical method used to validate the model. Section~\ref{sec:results_discussion} presents the results for circular, elliptical, and physiologically relevant rosettes and examines the effect of geometric scaling. Finally, Section~\ref{sec:conclusion} summarizes the main findings of the study.

	\section{Device configuration and mathematical model}
	\label{sec:model}
	\subsection{Device configuration}
\begin{figure}
		\centering
		\includegraphics[width=0.6\textwidth]{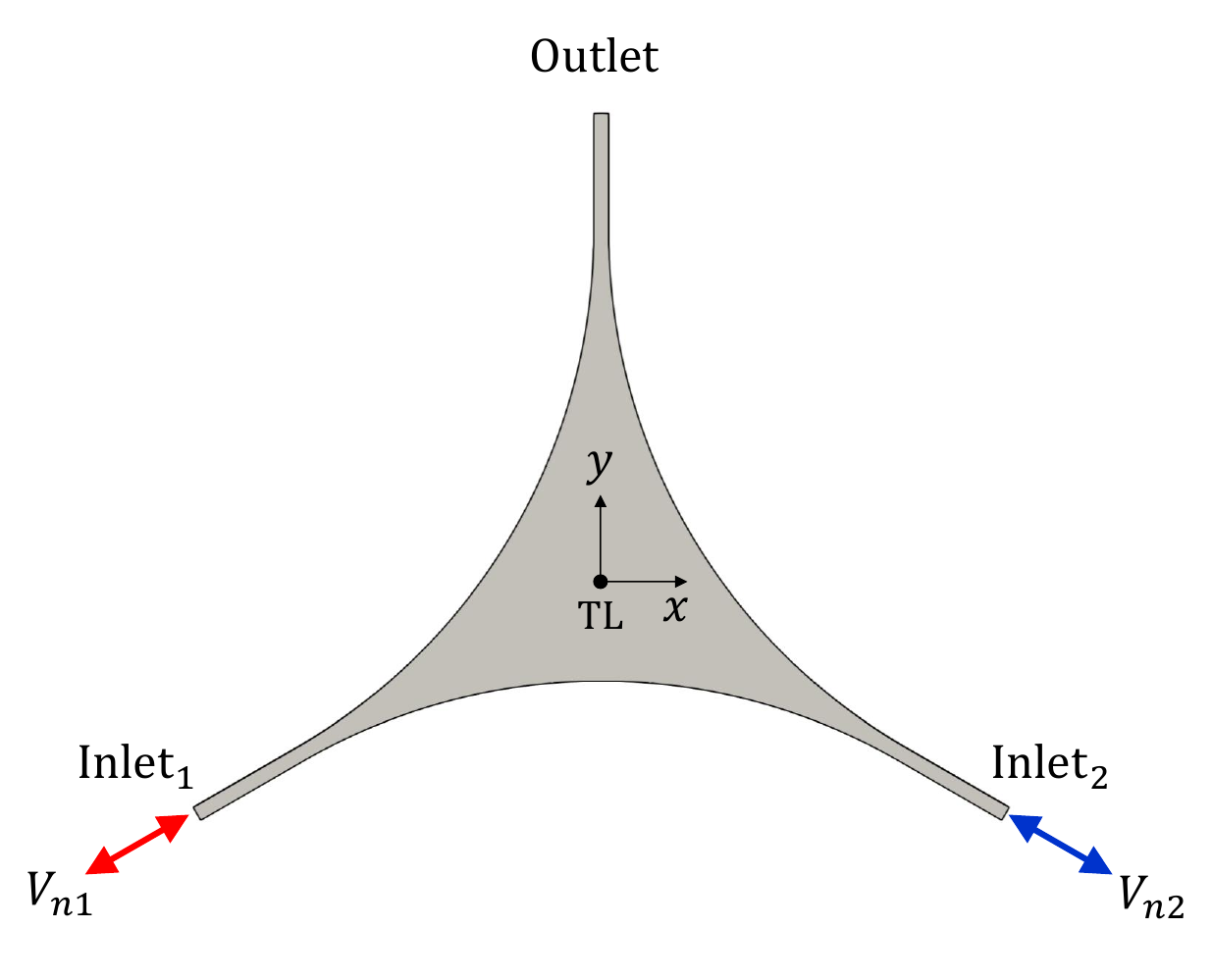}
		\caption{Lambda-shaped microfluidic device with three arms separated by $120^\circ$. The openings of the two bottom arms act as oscillatory velocity inlets, $\mathrm{Inlet}_1$ and $\mathrm{Inlet}_2$, with prescribed normal velocities $V_{n1}$ and $V_{n2}$, shown as red and blue vectors, respectively, while the top arm opening serves as an outlet. The coordinate system is defined with its origin at the centroid of the device, which serves as the test location (TL). The device has a circumscribing diameter of $15.5~\mathrm{mm}$, and all openings have a height of $100~\mu\mathrm{m}$ and a width of $250~\mu\mathrm{m}$.}\label{fig:schematic}
	\end{figure}

	The device consists of a lambda-shaped microfluidic channel, as shown in Figure~\ref{fig:schematic}. The device has three arms separated by $120^\circ$, with two lower arms serving as inlets, and the upper arm serving as an outlet. The channel height is $100~\mu\mathrm{m}$, the opening width is $250~\mu\mathrm{m}$, and the circumscribing diameter is $15.5~\mathrm{mm}$. The centroid of the device is taken as the TL. A Cartesian coordinate system is defined with the horizontal $x$ axis, the vertical $y$ axis, and the $z$ axis normal to the plane of the device. The two inlet streams interact within the device to produce temporal and spatial variations in velocity and WSS.
	
	\subsection{Mathematical model for inlet velocity prediction}
	We develop a mathematical model to determine the inlet velocity waveforms required to generate a prescribed shear rosette at the TL. The $\mathrm{WSS}_x(t)$ and $\mathrm{WSS}_y(t)$ are hence prescribed at each time, and the corresponding inlet velocities, $V_{n1}(t)$ and $V_{n2}(t)$, will be determined using the method described below. Because the viscous diffusion time across half the channel height, $t_\nu\sim(h/2)^2/\nu=0.54~\mathrm{ms}$, where $\nu=4.64\times10^{-6}~\mathrm{m^2\,s^{-1}}$, is much smaller than the targeted shear-rosette cycle period, $T=1~\mathrm{s}$. We hence treat the flow as quasi-steady, which allows the velocity profile to adjust rapidly to the inlet flow variations. The Reynolds number is $\sim 1$, as will be verified later for all cases considered. Under this approximation, the WSS at the TL is estimated from the instantaneous velocity using the fully developed channel-flow relation, where the WSS is related to the mean velocity, $\bar{u}$, as
	\begin{equation}
	\mathrm{WSS} = \frac{6\mu \bar{u}}{h},
	\label{eq:wss_fullydeveloped}
	\end{equation}
	$\mu$ is the dynamic viscosity and $h$ is the channel height in this expression. The WSS components are hence expressed in terms of the centroidal velocity components, $V_{x,c}$ and $V_{y,c}$, at the TL as
	\begin{equation}
	\mathrm{WSS}_x = \frac{6\mu V_{x,c}}{h}, \qquad
	\mathrm{WSS}_y = \frac{6\mu V_{y,c}}{h}.
	\label{eq:wss_components}
	\end{equation}
	These relationships are useful to completely describe the shear rosette based on the known velocity components.
	
	The inlet velocities are represented as
	\begin{equation}
	V_{n1} = V_0 \cos\eta, \qquad
	V_{n2} = V_0 \sin\eta,
	\label{eq:inlet_param}
	\end{equation}
	where $V_0$ controls the shear magnitude and $\eta$ controls its direction (Figure~\ref{fig:schematic}).
	
	To relate the inlet velocities to the velocity components at the TL, two geometry-dependent scale factors, $C_x$ and $C_y$, are used:
	\begin{equation}
	V_{x,c} = \frac{1}{C_x}(V_{n1} - V_{n2})\cos\left(\frac{\pi}{3}\right),
	\label{eq:vxc}
	\end{equation}
	and
	\begin{equation}
	V_{y,c} = \frac{1}{C_y}(V_{n1} + V_{n2})\sin\left(\frac{\pi}{3}\right).
	\label{eq:vyc}
	\end{equation}
	These expressions show that the difference between the inlet waveforms contributes to the $x$ component, whereas their sum contributes to the $y$ component. For the present geometry, $C_x$ and $C_y$ were evaluated using three steady-flow cases with inlet-velocity combinations corresponding to $(V_{n1},V_{n2})=(6,3)$, $(5,1)$, and $(4,2)~\mathrm{cm\,s^{-1}}$. For each case, the centroidal velocity components were obtained by averaging the CFD velocity profiles across the channel height and were substituted into Eqs.~(\ref{eq:vxc}) and (\ref{eq:vyc}). The mean values were $C_x=14.81$ and $C_y=13.74$, with variations below $0.03\%$ across the three cases. The rounded values $C_x=15$ and $C_y=14$ were used in subsequent calculations.
	
	Substituting Eqns.~(\ref{eq:inlet_param})--(\ref{eq:vyc}) into Eqn.~(\ref{eq:wss_components}) gives
	\begin{equation}
	\frac{\mathrm{WSS}_x(t)}{\mathrm{WSS}_y(t)}
	=
	\left(
	\frac{C_y}{C_x}
	\frac{\cos\eta(t) - \sin\eta(t)}{\cos\eta(t) + \sin\eta(t)}
	\frac{1}{\tan(\pi/3)}
	\right),
	\label{eq:eta_relation}
	\end{equation}
	which is used to determine $\eta(t)$ for a given target rosette.
	
	For known $\eta$, the amplitude $V_0$ was next determined by substituting Eqns.~(\ref{eq:inlet_param}) and (\ref{eq:vxc}) into the $x$-component of Eqn.~(\ref{eq:wss_components}) and is given by
	\begin{equation}
	V_0 = \frac{h\,\mathrm{WSS}_x(t)}{6\mu}
	\,
	\frac{C_x}{(\cos\eta(t) - \sin\eta(t))\cos(\pi/3)}.
	\label{eq:v0_relation}
	\end{equation}
	Thus, $\eta(t)$ and $V_0(t)$ together give the inlet velocity waveforms through Eqn.~(\ref{eq:inlet_param}).
	
	We represent the inlet waveforms using a sum-of-sines fit to obtain smooth velocity waveforms as functions of time which are next used as inlet velocity boundary conditions.
	
	For a circular rosette of magnitude 1 Pa, the fitted inlet velocity waveforms are given by
	\begin{equation}
	V_{n1} = 0.0579\sin(2\pi t + 0.492), \qquad
	V_{n2} = 0.0579\sin(2\pi t + 2.649),
	\label{eq:circular_rosette}
	\end{equation}
	These values are represented for an elliptical rosette as
	\begin{equation}
	V_{n1} = 0.0483\sin(2\pi t + 1.012), \qquad
	V_{n2} = 0.0483\sin(2\pi t + 2.126).
	\label{eq:elliptical_rosette}
	\end{equation}
	The flow fields generated using these inlet waveforms are discussed in Section~\ref{sec:regular_rosettes}. Similar waveforms for physiologically relevant rosettes are discussed in Section~\ref{sec:physiological_rosette}.
	
	\section{Numerical method}
	\label{sec:numerical_method}
	
	For the prescribed inlet velocity waveforms obtained from the analytical model, we perform three-dimensional, unsteady viscous flow simulations using Ansys Fluent 2026 R1 by solving the continuity and momentum conservation equations. No-slip boundary conditions were specified on all channel walls. Velocity inlet conditions were imposed at the two lower arm openings, whereas a pressure outlet condition was imposed at the upper arm opening. Pressure--velocity coupling was implemented using the coupled scheme, and the gradients were evaluated using the least-squares cell-based method. Second-order schemes were used for pressure and momentum; time advancement employed a first-order implicit scheme. The residual tolerance was set to $10^{-4}$, and the fluid properties included $\rho = 1055~\mathrm{kg/m^3}$ and $\mu = 0.0049~\mathrm{kg/(m\cdot s)}$.
	
	We selected the mesh and time-step based on the WSS at the TL which was the main parameter of interest in this work. Three meshes were tested: a coarse mesh with cell size $20~\mu\mathrm{m}$ (266,505 elements), a medium mesh with cell size $15~\mu\mathrm{m}$ (658,896 elements), and a fine mesh with cell size $10~\mu\mathrm{m}$ (2,112,370 elements). Mesh independence was assessed using the inlet velocity conditions corresponding to the circular shear rosette of magnitude $1~\mathrm{Pa}$ given by Eq.~\eqref{eq:circular_rosette}. For this case, the cycle period was $1~\mathrm{s}$, and the maximum velocity at either inlet was $0.05791~\mathrm{m\,s^{-1}}$, corresponding to a Reynolds number of $1.25$ based on the channel height. The WSS magnitude at the TL remained nearly constant over the cycle, with values of $0.97~\mathrm{Pa}$, $1.00~\mathrm{Pa}$, and $1.02~\mathrm{Pa}$ for the coarse, medium, and fine meshes, respectively. Relative to the fine mesh value, the coarse and medium mesh values differed by $4.9\%$ and $2.0\%$, respectively. The close agreement between the medium and fine mesh results indicates mesh independence; therefore, the fine mesh was used for all subsequent simulations. The fine mesh was used for all subsequent simulations. A similar check was performed for time-step sizes of $0.5~\mathrm{ms}$ and $1~\mathrm{ms}$. The centroidal WSS showed negligible variation between the two cases; therefore, a time-step size of $1~\mathrm{ms}$ was selected for all simulations.
	
	\section{Results and discussion}
	\label{sec:results_discussion}
	To assess how well the analytical model predicted the inlet velocities required to reproduce the desired shear rosette at the TL, we examined spatial variations within the device in the flow field, WSS, and $AR$. We used a circular, an elliptical, and a physiologically relevant rosette to assess these changes. Finally, we investigated the effects of geometric scaling on the computed flow parameters to assess how changes in the device dimensions influenced the resulting shear characteristics. A detailed discussion of the resulting flow field is presented for the circular rosette, whereas results from the elliptical and physiologically relevant cases are shown to demonstrate the generality of the methodology.
	
	\subsection{Circular and elliptical shear rosettes}
	\label{sec:regular_rosettes}
	
	\subsubsection{WSS conditions at the TL}
	\label{sec:circular_elliptical_rosette}
	
	\begin{figure}[t]
		\centering
		\begin{minipage}[b]{0.35\textwidth}\centering
			\includegraphics[width=\textwidth]{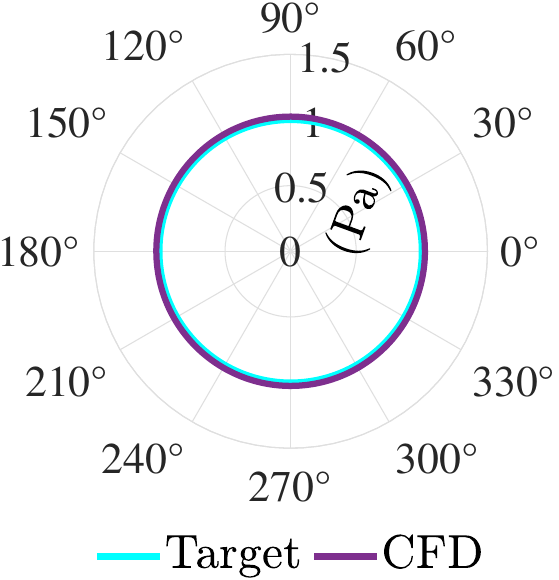}\par\smallskip
			\textbf{(a)}
		\end{minipage}\hspace{0.05\textwidth}
		\begin{minipage}[b]{0.45\textwidth}\centering
			\includegraphics[width=\textwidth]{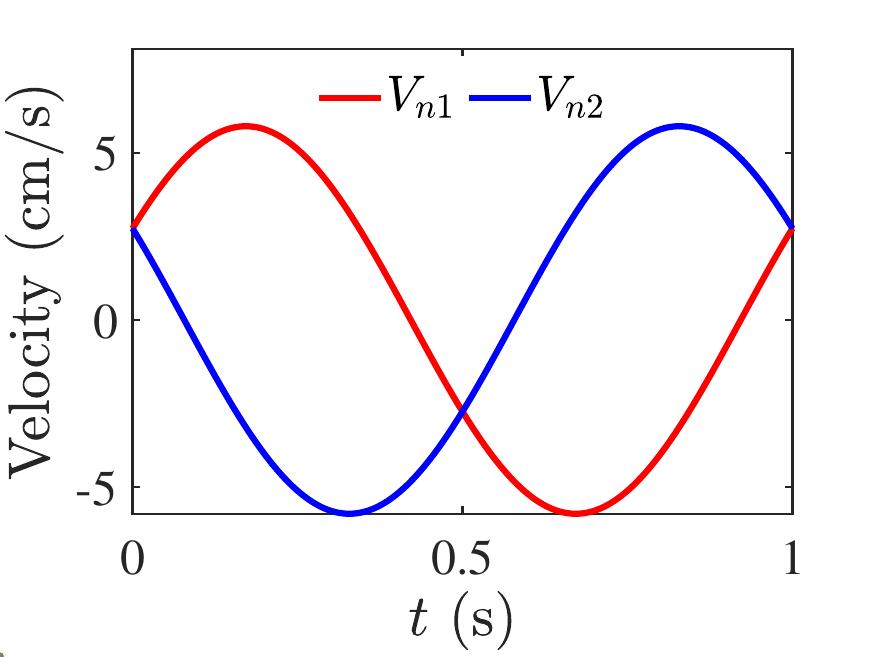}\par\smallskip
			\textbf{(b)}
		\end{minipage}
		\caption{Comparison between the target and computed (CFD) shear rosette for the circular case of magnitude 1 Pa. (a) Shear rosette showing close agreement between target and CFD. (b) Sinusoidal inlet velocity waveforms, $V_{n1}$ and $V_{n2}$, obtained from the analytical model are used to generate the circular shear rosette.}
		\label{fig:rosette_velo_circle}
	\end{figure}

	Figure~\ref{fig:rosette_velo_circle}(a) shows the target and computed (CFD) circular rosettes at the TL in the device. The computed rosette was obtained using the inlet velocities shown in Figure~\ref{fig:rosette_velo_circle}(b) which were based on the analytical model given in Eq.~\eqref{eq:circular_rosette}. A close agreement between these profiles demonstrates that the model accurately predicts the inlet conditions. The enclosed area of the computed rosette differs from that of the target rosette by $4.89\%$. For these inlet conditions, the Reynolds number, based on the TL velocity magnitude and channel height, is approximately $0.074$. Both inlet velocities vary sinusoidally in time, with a phase difference between them. This phase difference controls the direction of the velocity at the TL, whereas the amplitude controls the shear magnitude. Supplementary Video~1 shows how the instantaneous values of $V_{n1}$ and $V_{n2}$ correspond to the direction of the shear rosette at the TL over one cycle.

	\begin{figure}[t]
	\centering
	\begin{minipage}[b]{0.45\textwidth}\centering
	\includegraphics[width=\textwidth]{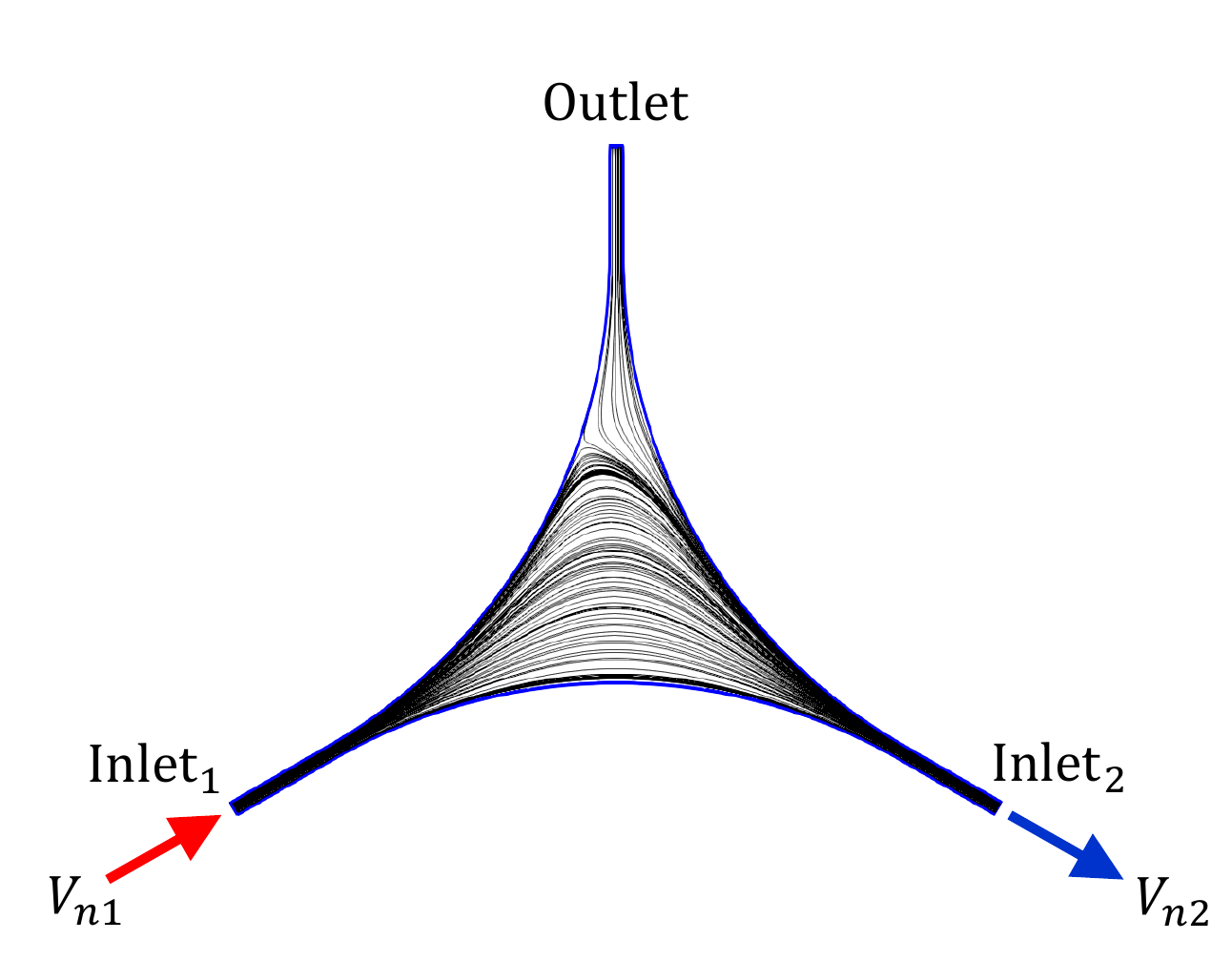}\par\smallskip
	\textbf{(a)} $T/4$
	\end{minipage}\hspace{0.05\textwidth}
	\begin{minipage}[b]{0.45\textwidth}\centering
	\includegraphics[width=\textwidth]{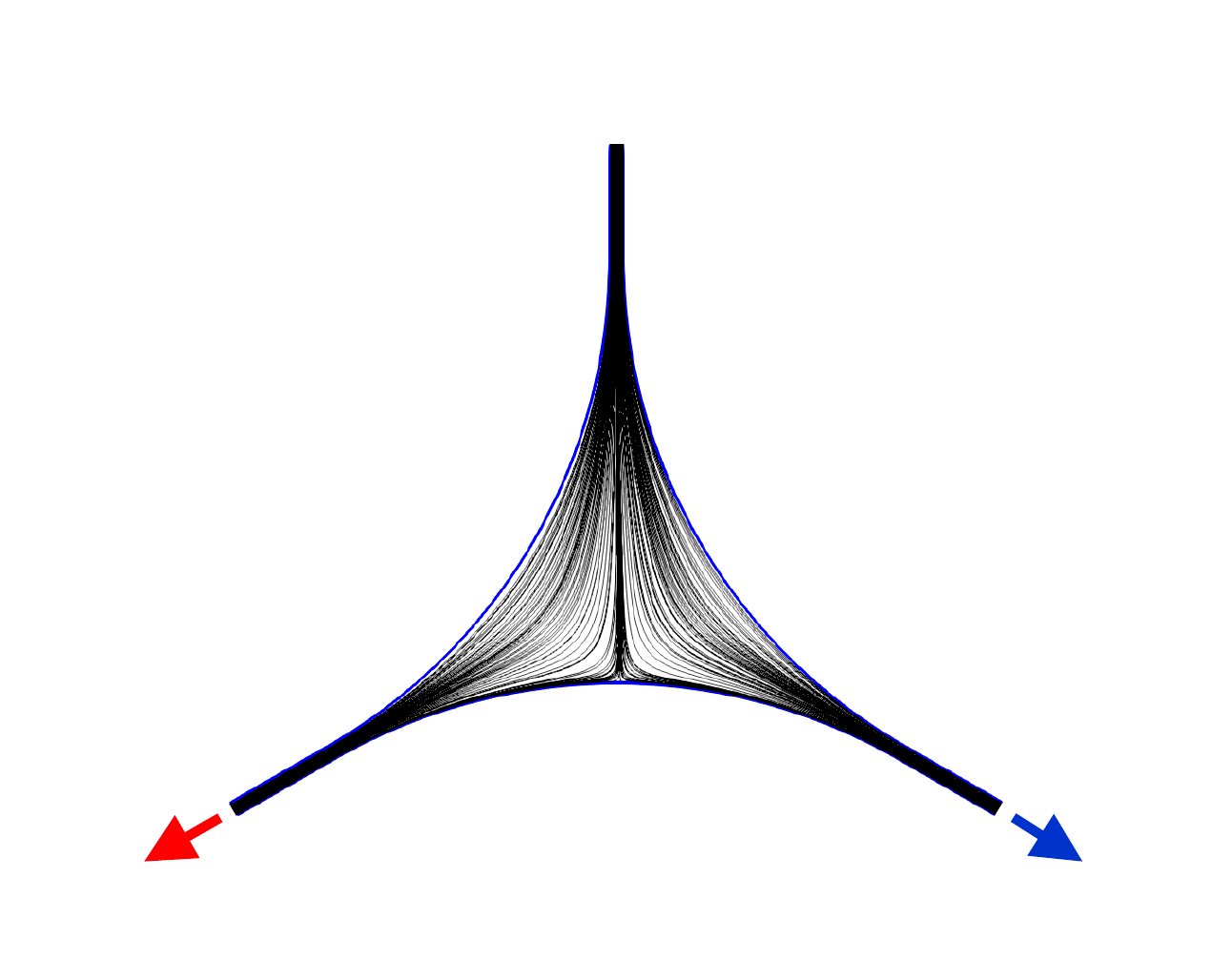}\par\smallskip
	\textbf{(b)} $2T/4$
	\end{minipage}

	\medskip
	\begin{minipage}[b]{0.45\textwidth}\centering
	\includegraphics[width=\textwidth]{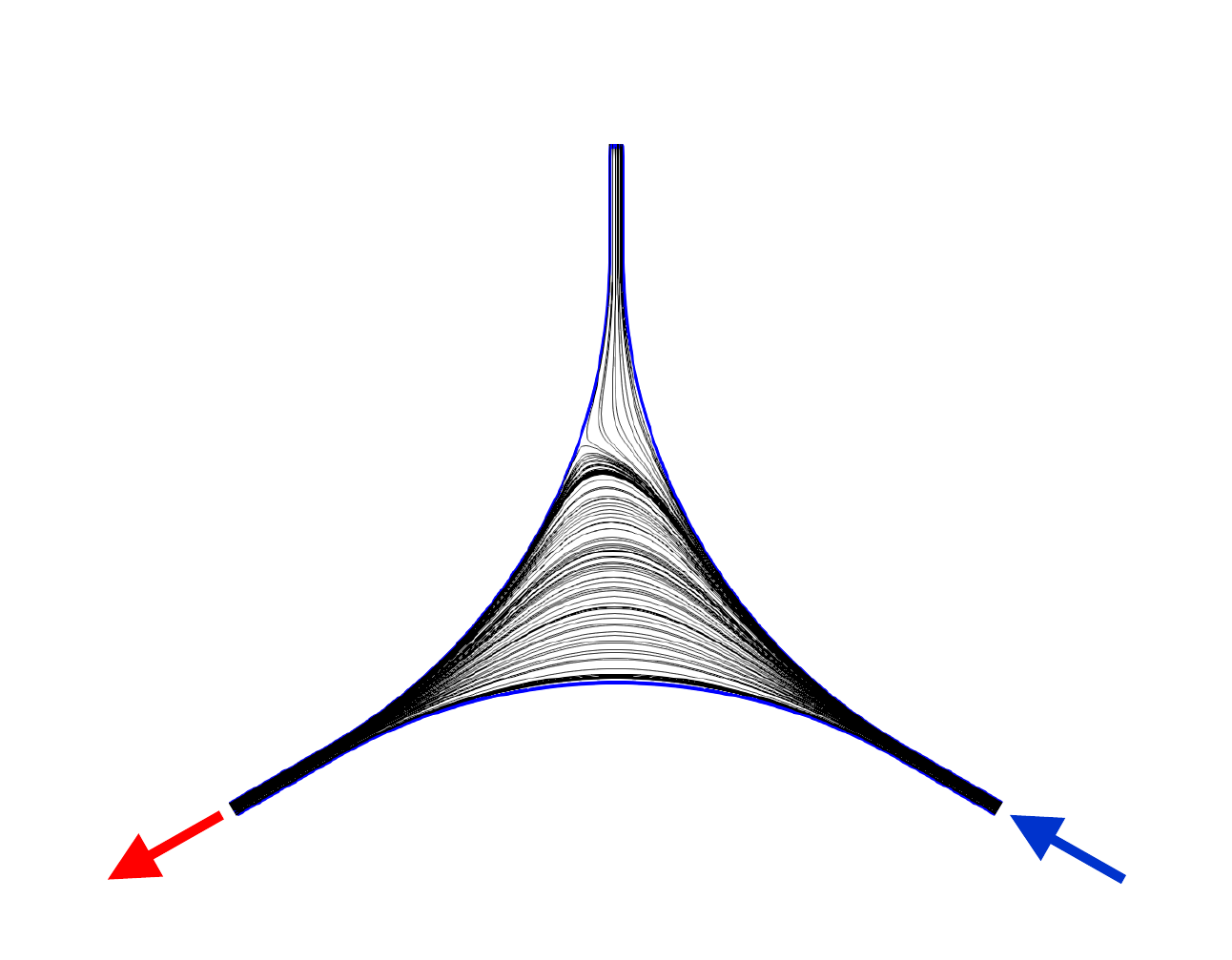}\par\smallskip
	\textbf{(c)} $3T/4$
	\end{minipage}\hspace{0.05\textwidth}
	\begin{minipage}[b]{0.45\textwidth}\centering
	\includegraphics[width=\textwidth]{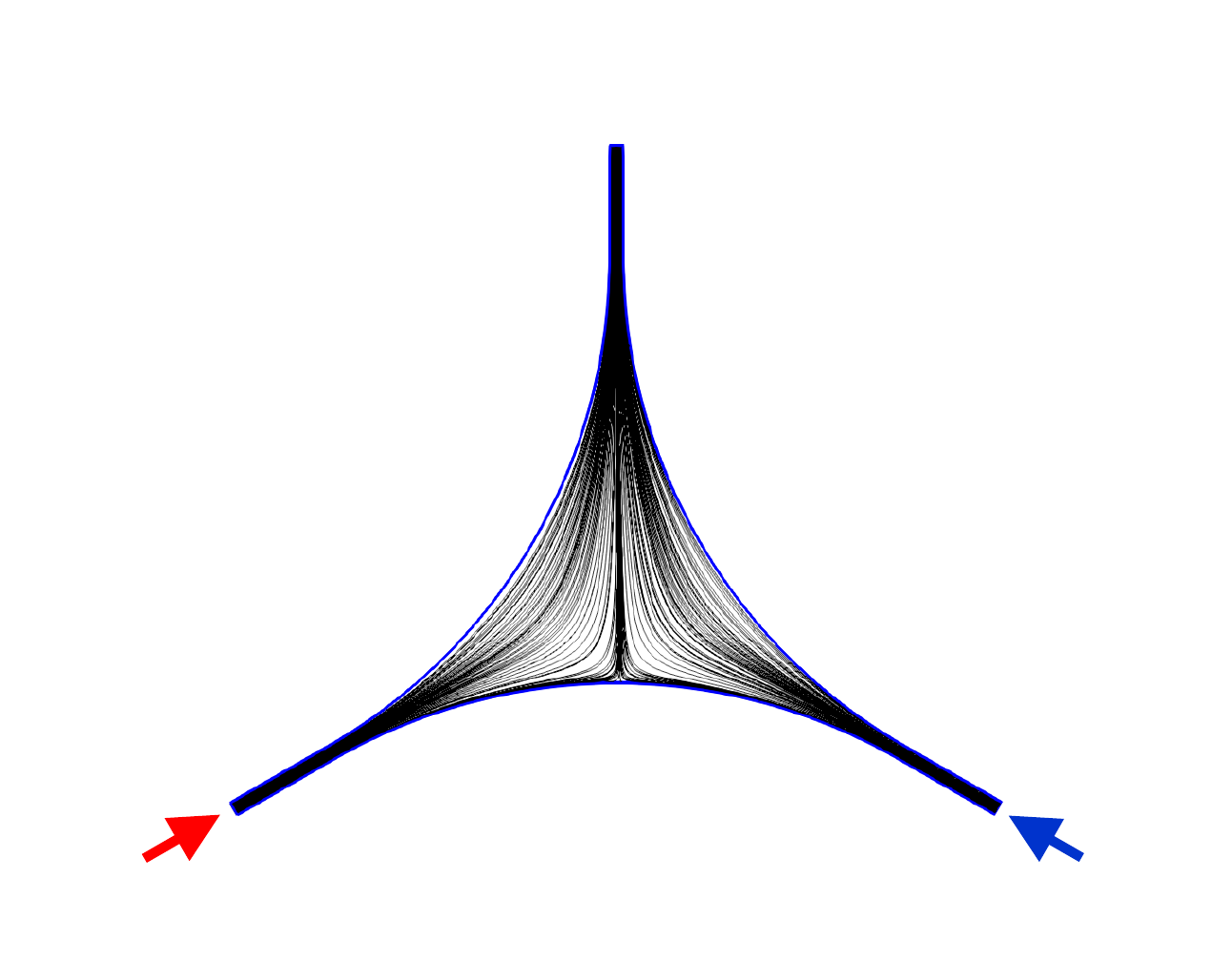}\par\smallskip
	\textbf{(d)} $T$
	\end{minipage}
	\caption{Streamlines for the circular shear rosette at (a) $T/4$, (b) $2T/4$, (c) $3T/4$, and (d) $T$, where $T = 1\,\mathrm{s}$ is the time period. Streamlines are shown in black, and the channel boundary in blue. The inlet velocities at $\mathrm{Inlet}_1$ and $\mathrm{Inlet}_2$, $V_{n1}$ and $V_{n2}$, are shown as red and blue vectors, respectively. Annotations shown in panel (a) apply to all panels.}
	\label{fig:streamline_circle}
	\end{figure}

	The streamline patterns (Figure~\ref{fig:streamline_circle}) illustrate how variations in the shear vector result from interactions between the two inlet streams at the TL located at the device centroid. Supplementary Video~2 shows changes in streamline patterns over one cycle. The red and blue arrows shown in the figure indicate the instantaneous inlet velocities at Inlet$_1$ and Inlet$_2$, respectively; longer arrows correspond to higher velocity ($\approx$~5.1 cm/s), and shorter arrows to lower velocity ($\approx$~2.7 cm/s). At the beginning of the cycle, fluid from the two lower arms enters the device almost symmetrically and moves toward the outlet. The dividing streamline separating the two inlet streams is nearly straight. At $T/4$ (Figure~\ref{fig:streamline_circle}(a)), one inlet injects fluid whereas the other draws it out, creating a cross-flow across the device that bends the dividing streamline to create an asymmetric pattern. At $2T/4$ (Figure~\ref{fig:streamline_circle}(b)), both inlets draw fluid with comparable strength, restoring symmetry and making the dividing streamline nearly vertical. At $3T/4$ (Figure~\ref{fig:streamline_circle}(c)), the flow directions at the two inlets reverse relative to Figure~\ref{fig:streamline_circle}(a), causing the reappearance of the asymmetric pattern. Finally, by $T$, as seen in Figure~\ref{fig:streamline_circle}(d), both inlets inject fluid toward the outlet, bringing the flow to its initial symmetric state. Thus, over one cycle, the flow field transitions smoothly between symmetric and asymmetric configurations, thereby generating a circular shear rosette at the TL.\par
	
	\begin{figure}[t]
		\centering
		\begin{minipage}[b]{0.45\textwidth}\centering
			\includegraphics[width=\textwidth]{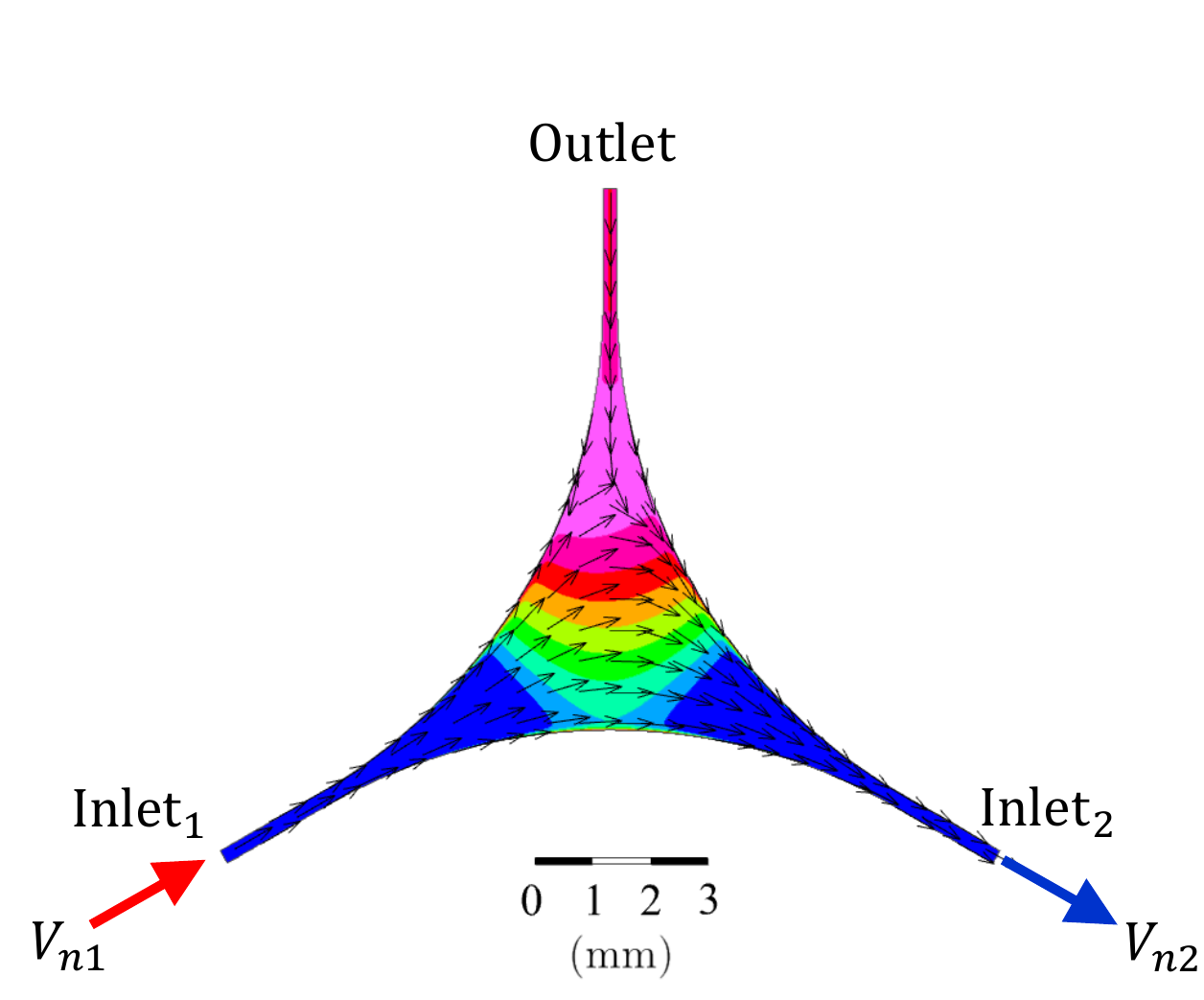}\par\smallskip
			\textbf{(a)} $T/4$
		\end{minipage}\hspace{0.05\textwidth}
		\begin{minipage}[b]{0.45\textwidth}\centering
			\includegraphics[width=\textwidth]{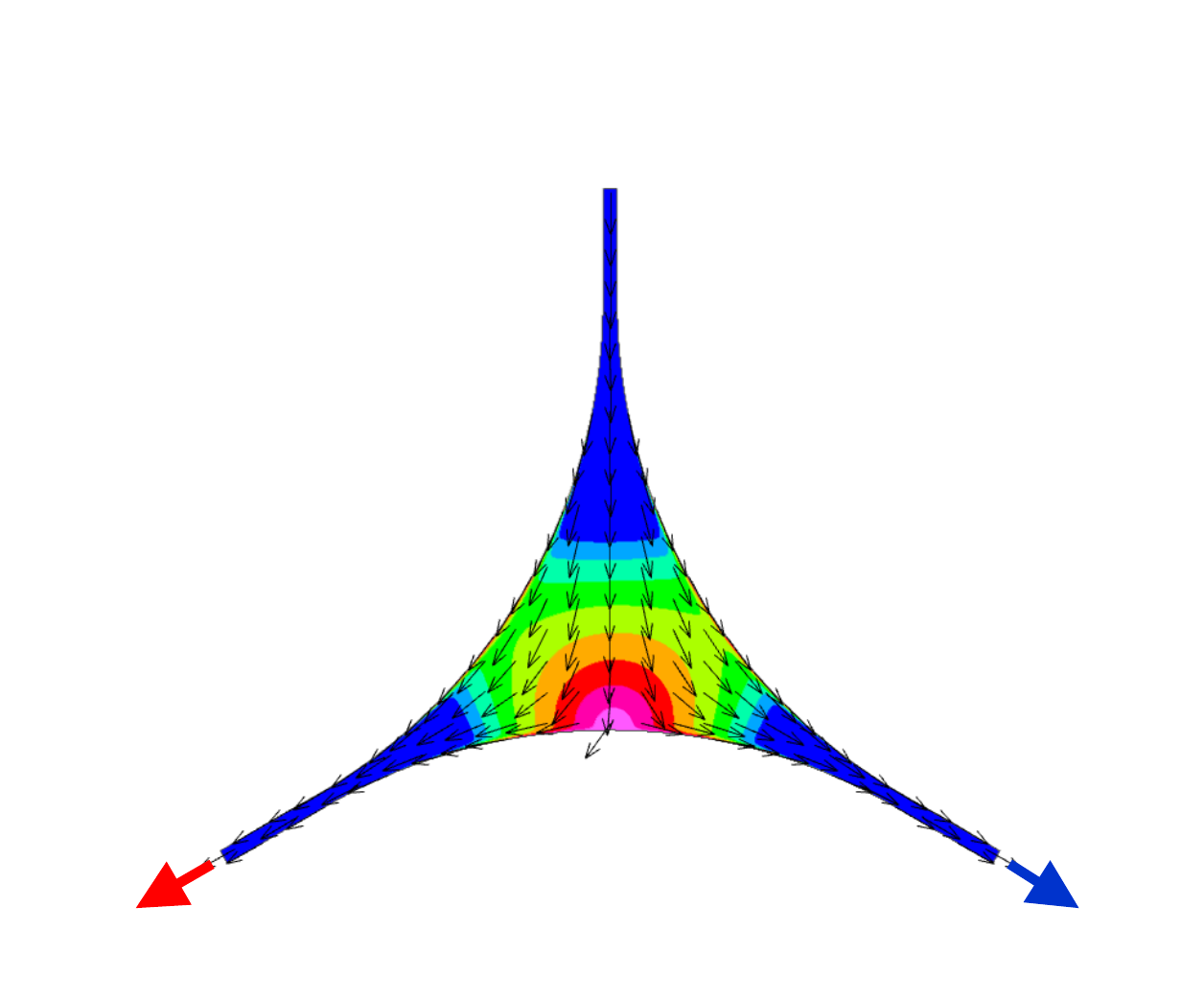}\par\smallskip
			\textbf{(b)} $2T/4$
		\end{minipage}
		
		\medskip
		\begin{minipage}[b]{0.45\textwidth}\centering
			\includegraphics[width=\textwidth]{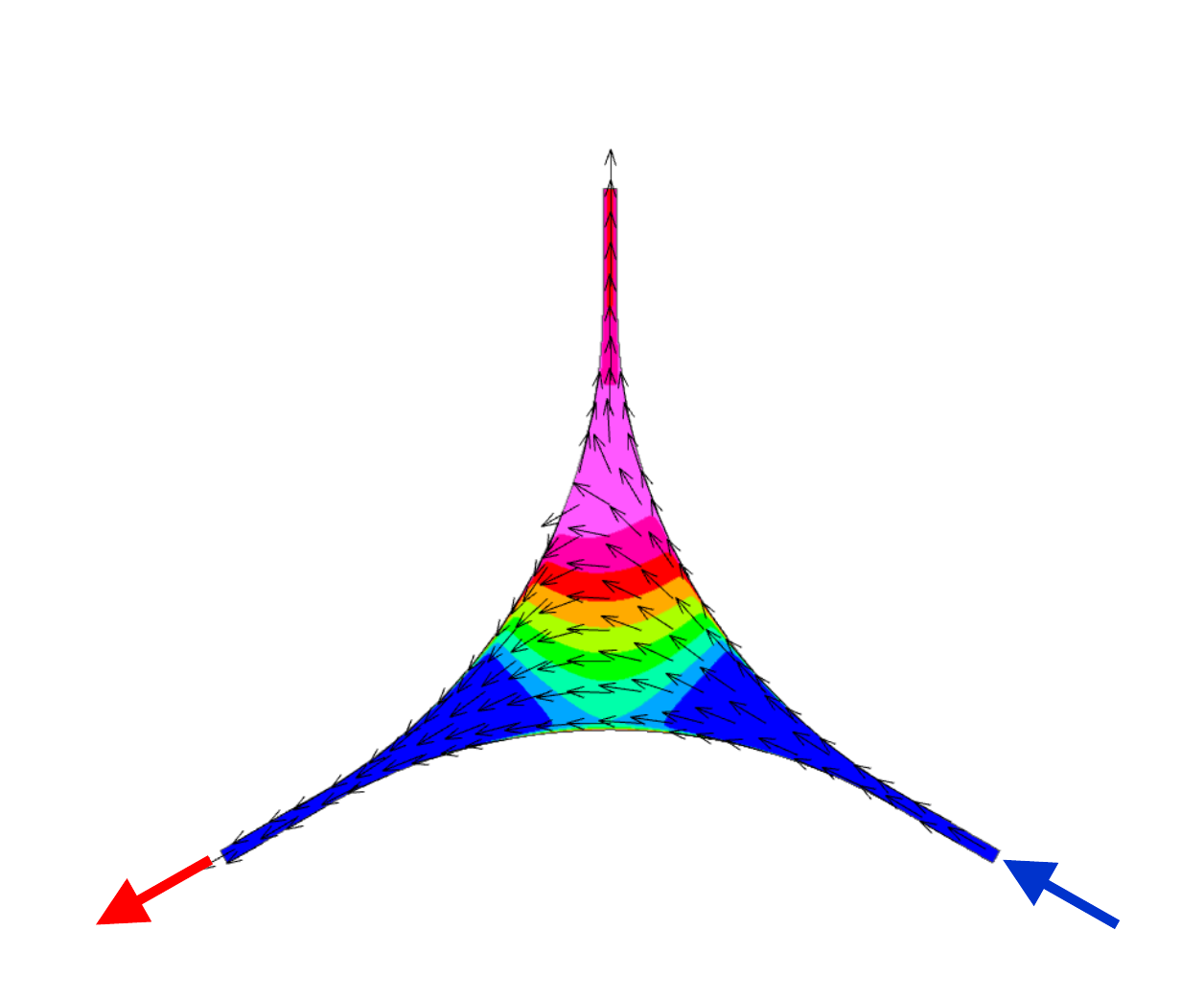}\par\smallskip
			\textbf{(c)} $3T/4$
		\end{minipage}\hspace{0.05\textwidth}
		\begin{minipage}[b]{0.45\textwidth}\centering
			\includegraphics[width=\textwidth]{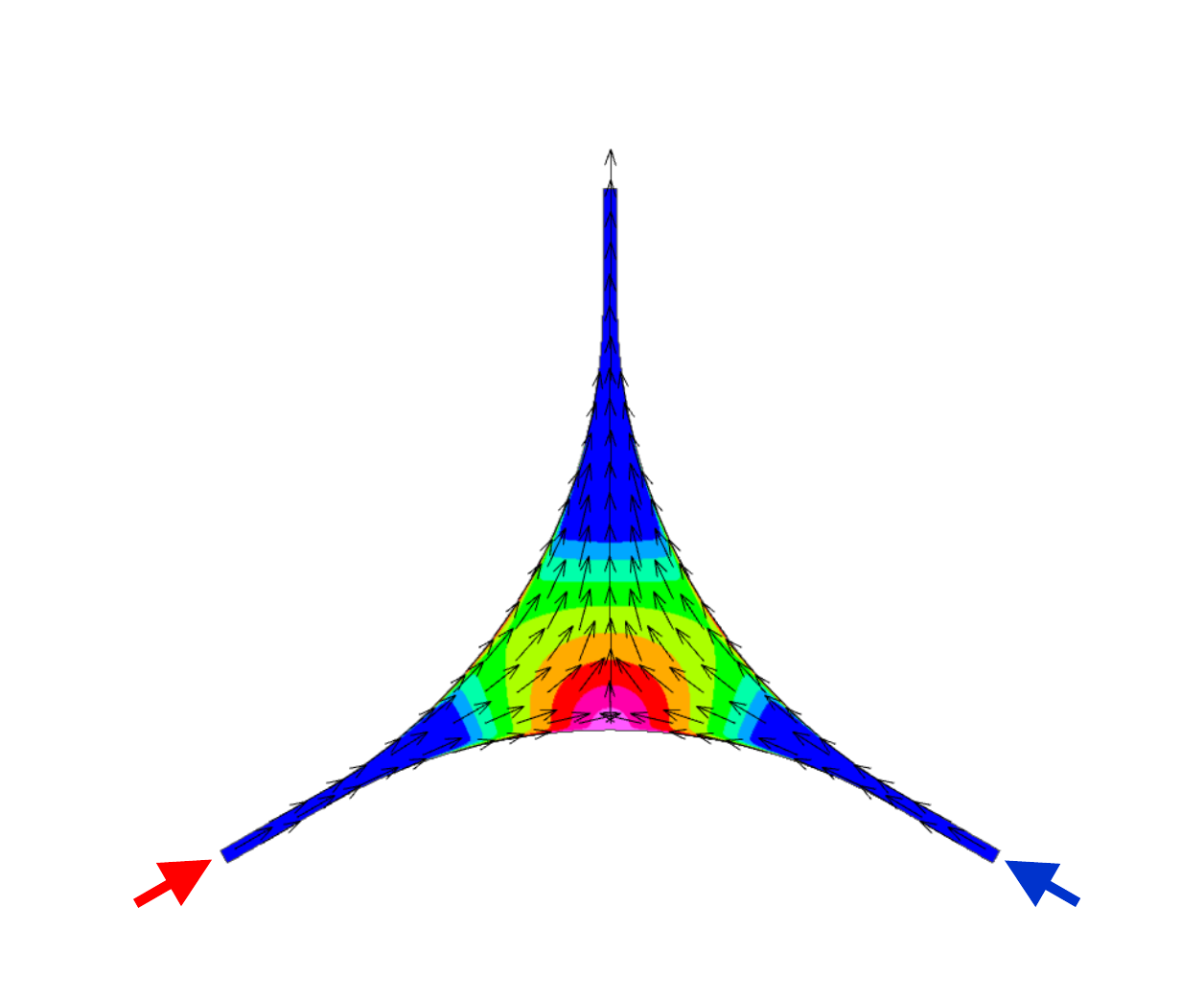}\par\smallskip
			\textbf{(d)} $T$
		\end{minipage}
		
		\medskip
		\includegraphics[width=0.30\textwidth]{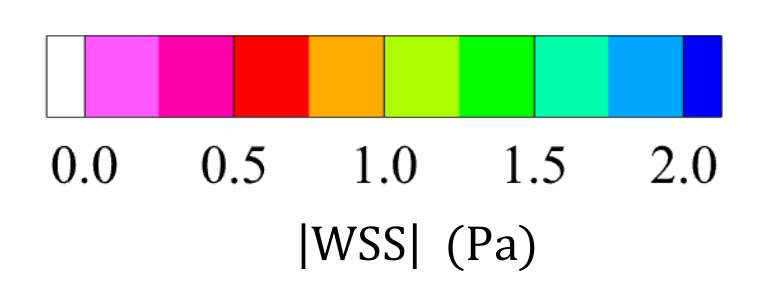}
		\caption{Contour plots of wall shear stress magnitude, $|\mathrm{WSS}|$, for the circular shear rosette at (a) $T/4$, (b) $2T/4$, (c) $3T/4$, and (d) $T$, where $T = 1\,\mathrm{s}$ is the time period. The inlet velocities at $\mathrm{Inlet}_1$ and $\mathrm{Inlet}_2$, $V_{n1}$ and $V_{n2}$, are shown as red and blue vectors, respectively. Annotations shown in panel (a) apply to all panels.}
		\label{fig:wss_circle}
	\end{figure}

	This pattern is also reflected in the WSS contours seen in Figure~\ref{fig:wss_circle}. We set the WSS contour levels in the lambda device within this range based on reported time-averaged WSS values of about $1.0$--$1.5~\mathrm{Pa}$ in curved arterial regions~\citep{Wentzel2012,Chatzizisis2007}. Supplementary Video~3 shows the WSS contour variations over one cycle. The WSS magnitude at the TL remains constant throughout the cycle for the circular rosette, whereas it varies at other locations in the device. During most of the cycle, the WSS is higher near the inlet arms because of their smaller cross-sectional areas, with values exceeding approximately $2~\mathrm{Pa}$ close to the inlets. The WSS distribution is nearly symmetric about the vertical axis when both inlets inject or draw fluid (Figure~\ref{fig:wss_circle}(b,d)). When one inlet injects fluid and the other draws it out, the distribution becomes asymmetric, with a low-shear region forming near the centroid (Figure~\ref{fig:wss_circle}(a,c)).\par
	
	\begin{figure}[t]
		\centering
		\begin{minipage}[b]{0.35\textwidth}\centering
			\includegraphics[width=\textwidth]{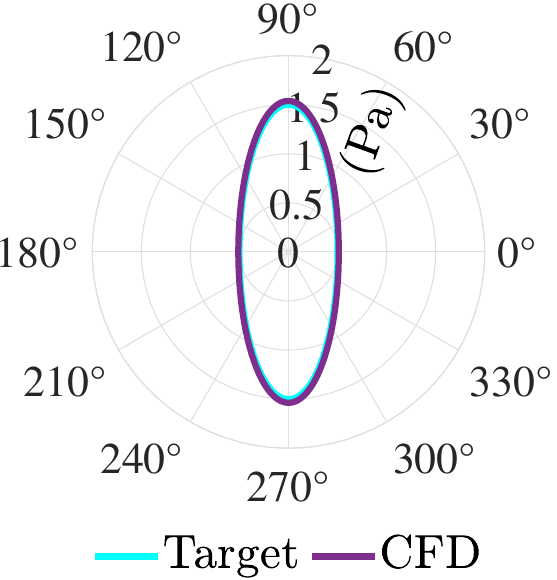}\par\smallskip
			\textbf{(a)}
		\end{minipage}\hspace{0.05\textwidth}
		\begin{minipage}[b]{0.45\textwidth}\centering
			\includegraphics[width=\textwidth]{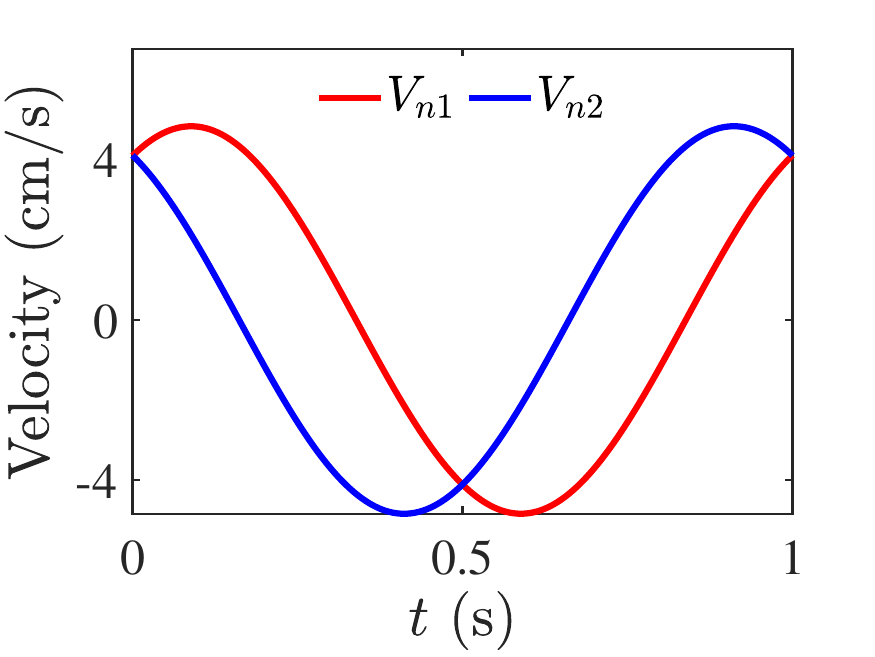}\par\smallskip
			\textbf{(b)}
		\end{minipage}
		\caption{Comparison between the target and computed (CFD) shear rosettes for the elliptical case. (a) Shear rosette showing close agreement between target and CFD. (b) Inlet velocity waveforms, $V_{n1}$ and $V_{n2}$, from the analytical model are used to generate the elliptical shear rosette.}
		\label{fig:rosette_velo_ellipse}
	\end{figure}
	
	We next consider the elliptical rosette with a minor-to-major axis ratio of $0.33$. Figure~\ref{fig:rosette_velo_ellipse}(a) shows close agreement between the target and computed (CFD) rosettes at the TL in the device. The enclosed area of the computed rosette differs from that of the target rosette by $4.88\%$. Thus, the model can also reproduce rosettes with unequal shear magnitudes in different directions. Figure~\ref{fig:rosette_velo_ellipse}(b) shows the corresponding inlet velocity waveforms given by \eqref{eq:elliptical_rosette}. For these inlet conditions, the maximum Reynolds numbers, based on the centroidal and inlet velocity magnitudes and the channel height, are approximately $0.21$ and $1.04$, respectively. Unlike the circular case, the shear magnitude is larger along one axis and smaller along the perpendicular axis, giving the rosette its elongated shape. The inlet waveforms remain sinusoidal, but their phase relation produces an uneven distribution of shear over the cycle.

	\subsubsection{WSS conditions at other device locations}
	\label{sec:wss_other_locations}
	
	\begin{figure}[t]
	\centering
	\begin{minipage}[b]{0.45\textwidth}\centering
		\includegraphics[width=\textwidth]{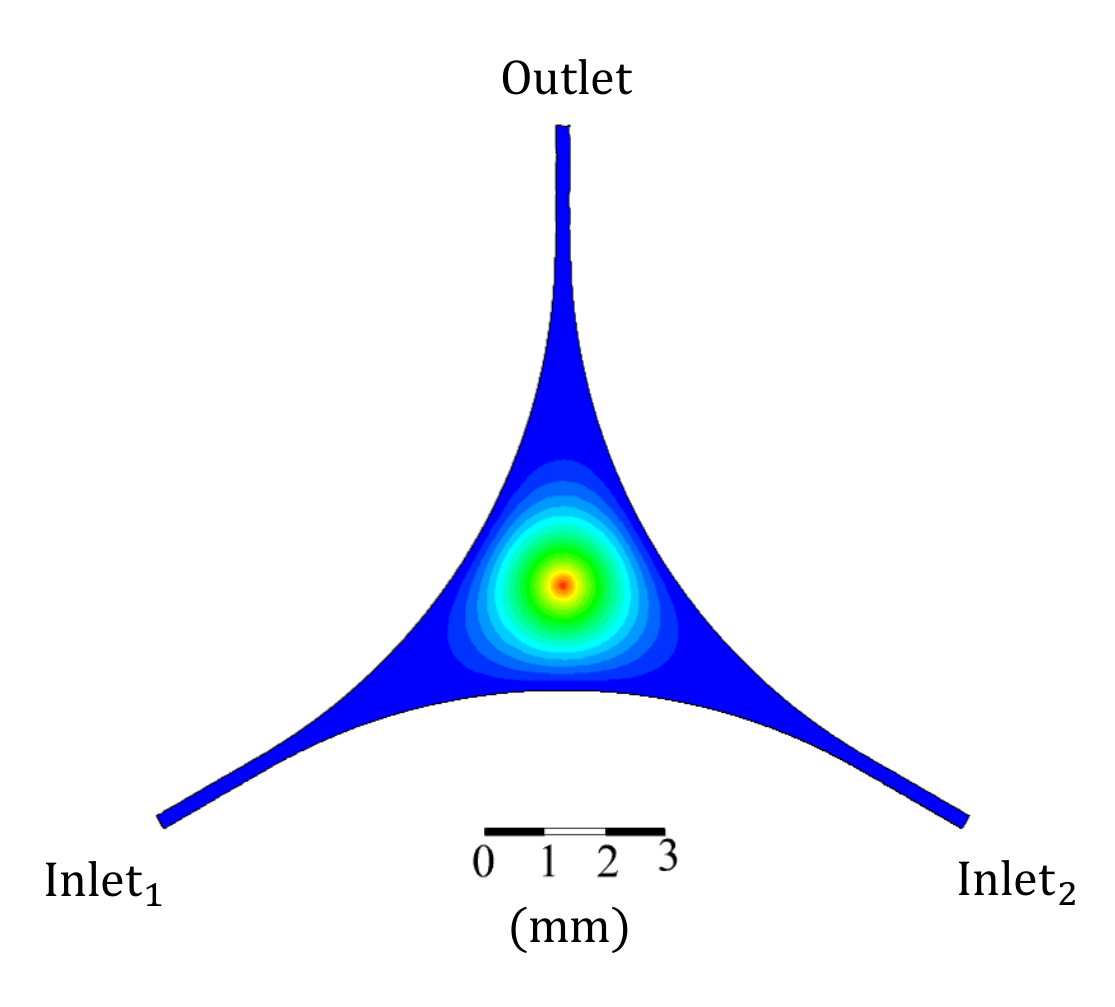}\par\smallskip
		\textbf{(a)}
	\end{minipage}\hspace{0.05\textwidth}
	\begin{minipage}[b]{0.45\textwidth}\centering
		\includegraphics[width=\textwidth]{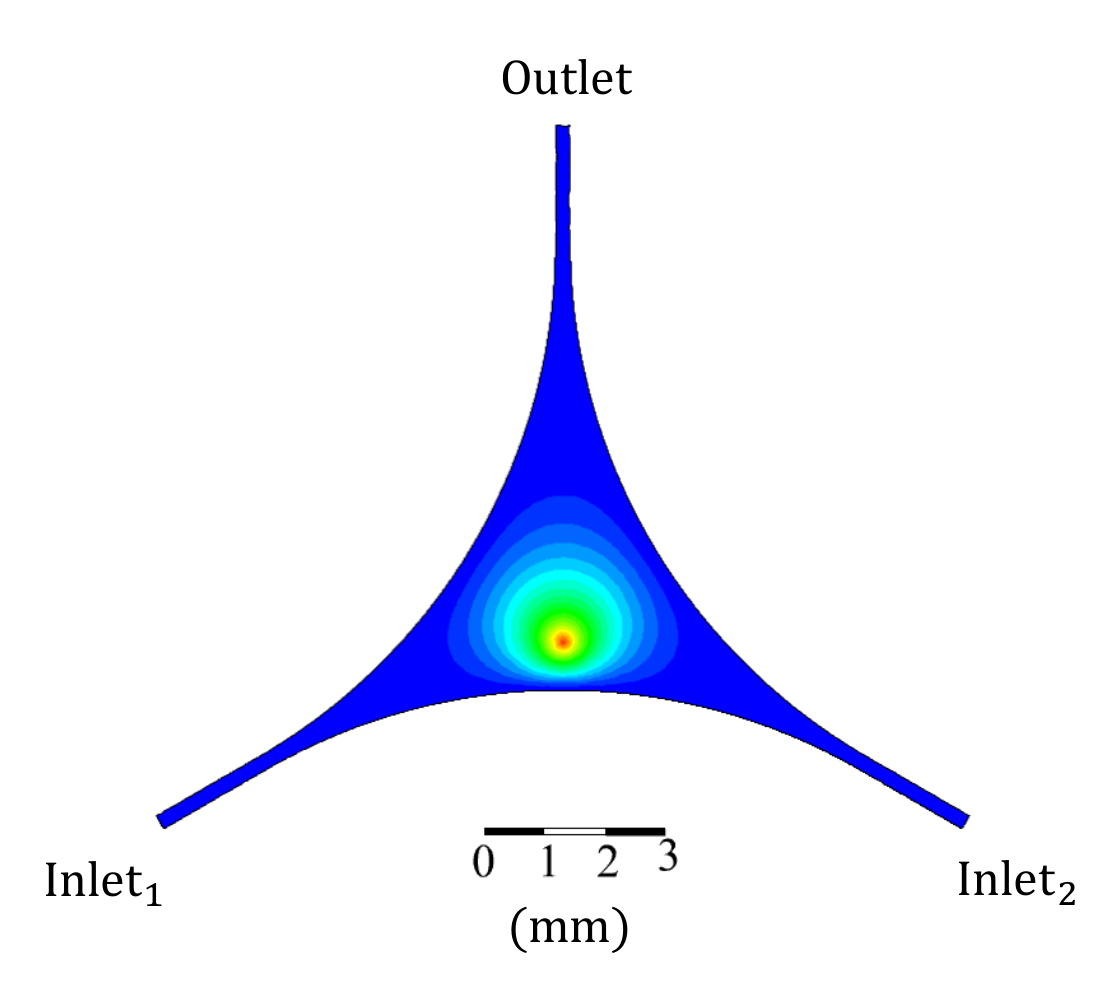}\par\smallskip
		\textbf{(b)}
	\end{minipage}
		
	\medskip
	\includegraphics[width=0.45\textwidth]{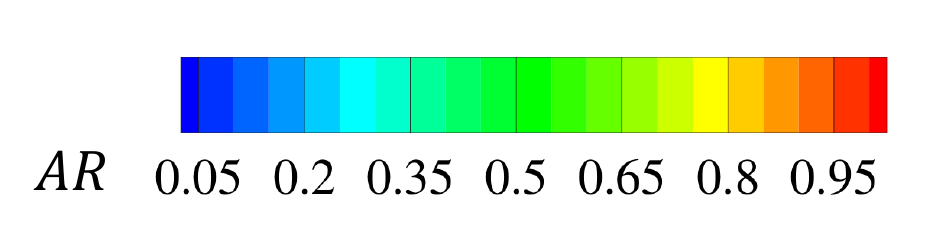}
	\caption{Contour plot of anisotropy ratio, $AR$, in the lambda device for (a) the circular shear rosette and (b) the elliptical shear rosette. $AR = 1$ corresponds to purely biaxial shear, and $AR = 0$ to purely uniaxial shear.}
	\label{fig:AR_circle_ellipse}
	\end{figure}

	\begin{figure}[t]
	\centering
	\begin{minipage}[b]{0.45\textwidth}\centering
		\includegraphics[width=\textwidth]{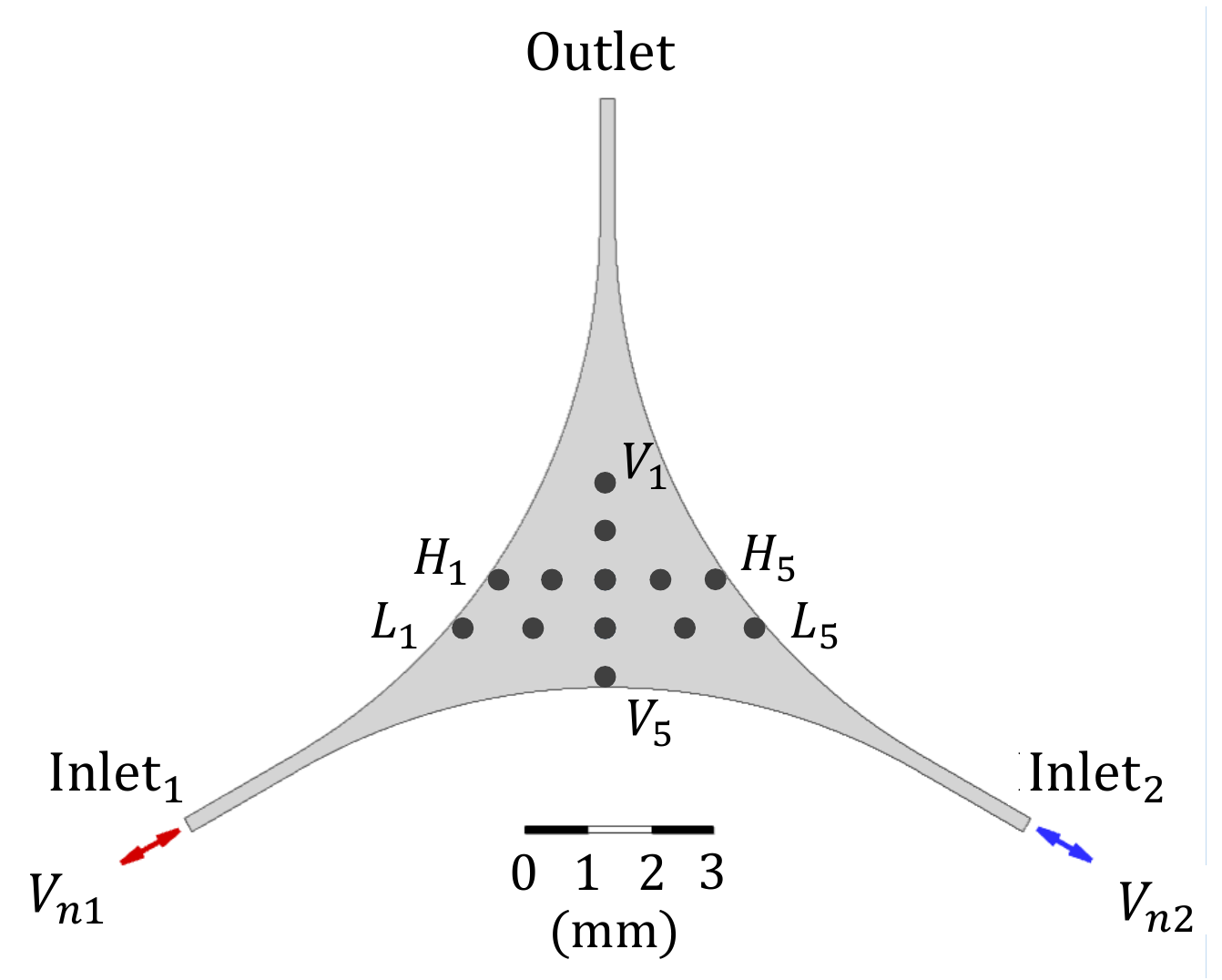}\par\smallskip
		\textbf{(a)}
	\end{minipage}\hspace{0.05\textwidth}
	\begin{minipage}[b]{0.35\textwidth}\centering
		\includegraphics[width=\textwidth]{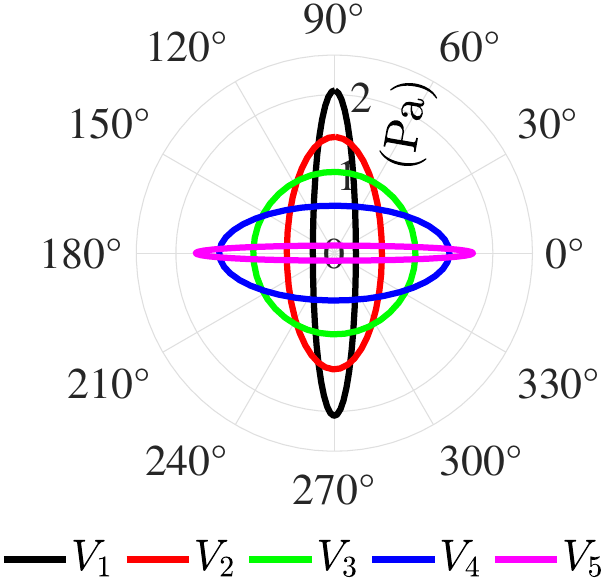}\par\smallskip
		\textbf{(b)}
	\end{minipage}
		
	\medskip
	\begin{minipage}[b]{0.35\textwidth}\centering
		\includegraphics[width=\textwidth]{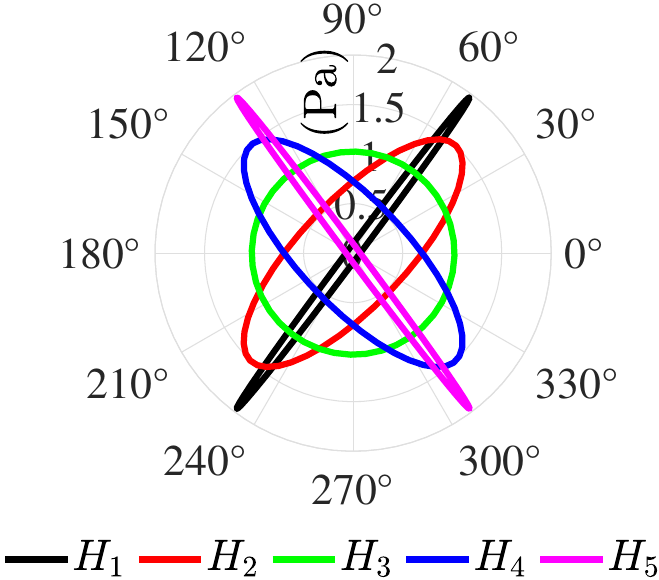}\par\smallskip
		\textbf{(c)}
	\end{minipage}   \hspace{0.05\textwidth}
	\begin{minipage}[b]{0.35\textwidth}\centering
		\includegraphics[width=\textwidth]{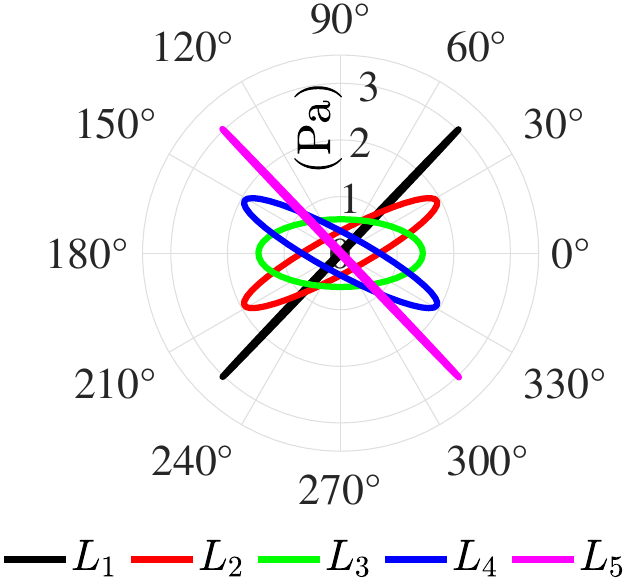}\par\smallskip
		\textbf{(d)}
	\end{minipage}
	\caption{Spatial variation of shear rosettes in the lambda device for the circular rosette case. Panel (a) shows the sampling locations used for extracting the shear rosettes. The vertical line, $V_1$--$V_5$, is located along the channel centerline at $x = 0$, with $y = 1.6,\ 0.8,\ 0,\ -0.8$, and $-1.6$ mm, respectively. The centroidal horizontal line, $H_1$--$H_5$, lies at $y = 0$, with $x = -1.8,\ -0.9,\ 0,\ 0.9$, and $1.8$ mm, respectively. The lower horizontal line, $L_1$--$L_5$, lies at $y = -0.8$ mm, with $x = -2.4,\ -1.2,\ 0,\ 1.2$, and $2.4$ mm, respectively. Panels (b)--(d) show the shear rosettes along the vertical, centroidal horizontal, and lower horizontal lines, respectively.}
	\label{fig:Rosette_V_H_L_circle}
	\end{figure}

	The prescribed shear rosette is produced at the TL located at the centroid of the device, where experiments may be performed to study endothelial-cell responses to this particular WSS condition. At other locations in the device, different WSS conditions and shear rosettes arise. For example, Figure~\ref{fig:wss_circle} shows the spatial variation in WSS magnitude at different time instants. This variation demonstrates the presence of WSS gradients across the device. To further characterize these spatially varying WSS conditions, we use the anisotropy ratio, $AR$~\citep{Krishna2020}, defined as the ratio of the minor to the major principal-axis length of the local shear rosette. Here, $AR=1$ represents fully biaxial shear, whereas $AR=0$ represents uniaxial shear. The spatial $AR$ distribution corresponding to the circular rosette at the TL is shown in Figure~\ref{fig:AR_circle_ellipse}(a). Moving away from the centroid toward the arms, the WSS magnitude changes, whereas $AR$ values gradually decrease, indicating increasingly uniaxial shear. Thus, the device provides a gradual transition from strongly biaxial shear near the centroid to nearly uniaxial shear toward the inlet arms. A large spatial variation in $AR$ is also observed for the elliptical rosette at the TL (Figure~\ref{fig:AR_circle_ellipse}(b)). Notably, a locally circular rosette ($AR=1$) occurs just below the centroid, where the WSS magnitude also varies spatially (not shown).\par

	To further examine the spatial variation of the local shear environment, we consider the shear rosettes at selected locations within the device, as shown in Figure~\ref{fig:Rosette_V_H_L_circle}(a). Strongly elongated rosettes indicate predominantly uniaxial shear, whereas nearly circular rosettes indicate strongly biaxial shear conditions. Along the vertical line, $V_1$--$V_5$ (Figure~\ref{fig:Rosette_V_H_L_circle}(b)), the rosettes change from vertically elongated near the outlet ($V_1$) to circular at the centroid ($V_3$), and then become horizontally elongated in the lower region ($V_5$). Along the horizontal line passing through the centroid, $H_1$--$H_5$ (Figure~\ref{fig:Rosette_V_H_L_circle}(c)), the rosettes near the side regions, $H_1$ and $H_5$, are strongly elongated and inclined, whereas those toward the TL gradually become less elongated, with $H_3$ having a circular shape. Along the lower row, $L_1$--$L_5$ (Figure~\ref{fig:Rosette_V_H_L_circle}(d)), the rosettes are more elongated, with those at $L_1$ and $L_5$ being uniaxial. Together, these rosettes show that the analytical methods can generate a broad range of controlled shear environments across different regions of the device that range from strongly biaxial to predominantly uniaxial conditions.

	\subsection{Physiological shear rosette}
	\label{sec:physiological_rosette}
	
	\begin{figure}[t]
		\centering
		\begin{minipage}[b]{0.45\textwidth}\centering
			\includegraphics[width=\textwidth]{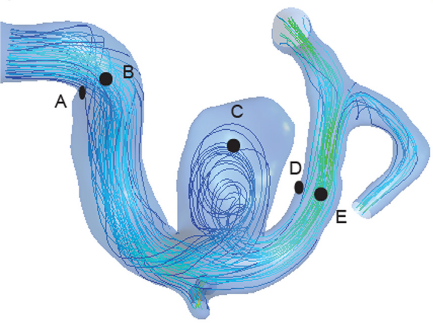}\par\smallskip
			\textbf{(a)}
		\end{minipage}\hfill
		\begin{minipage}[b]{0.35\textwidth}\centering
			\includegraphics[width=\textwidth]{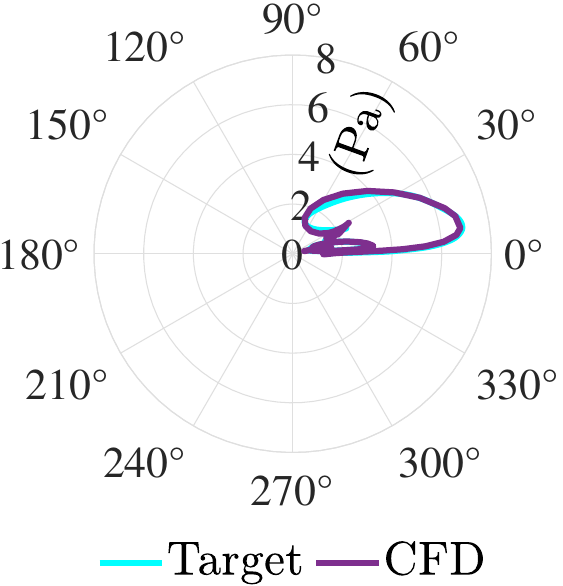}\par\smallskip
			\textbf{(b)}
		\end{minipage}
		
		\medskip
		\begin{minipage}[b]{0.45\textwidth}\centering
			\includegraphics[width=\textwidth]{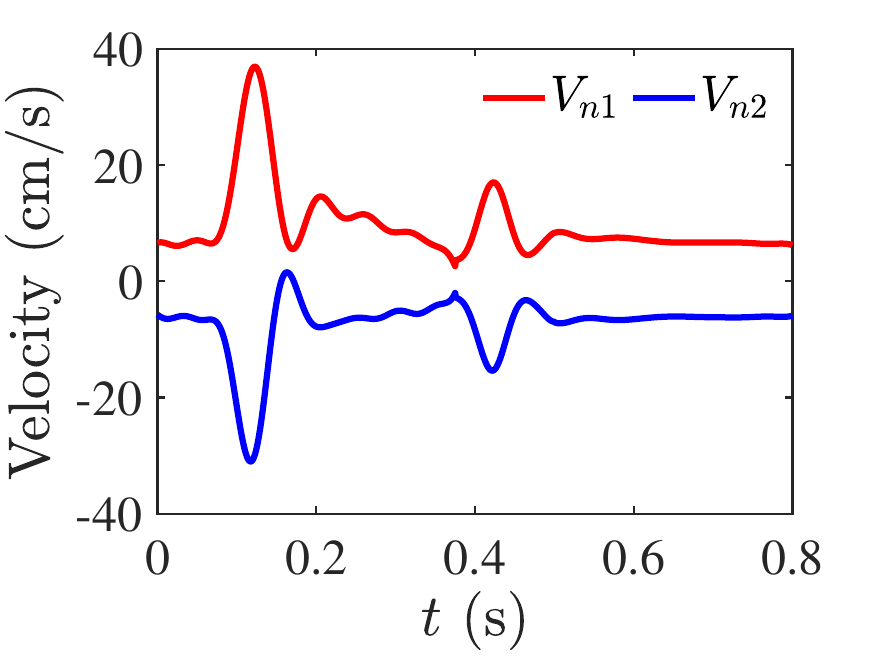}\par\smallskip
			\textbf{(c)}
		\end{minipage}\hfill
		\begin{minipage}[b]{0.45\textwidth}\centering
			\includegraphics[width=\textwidth]{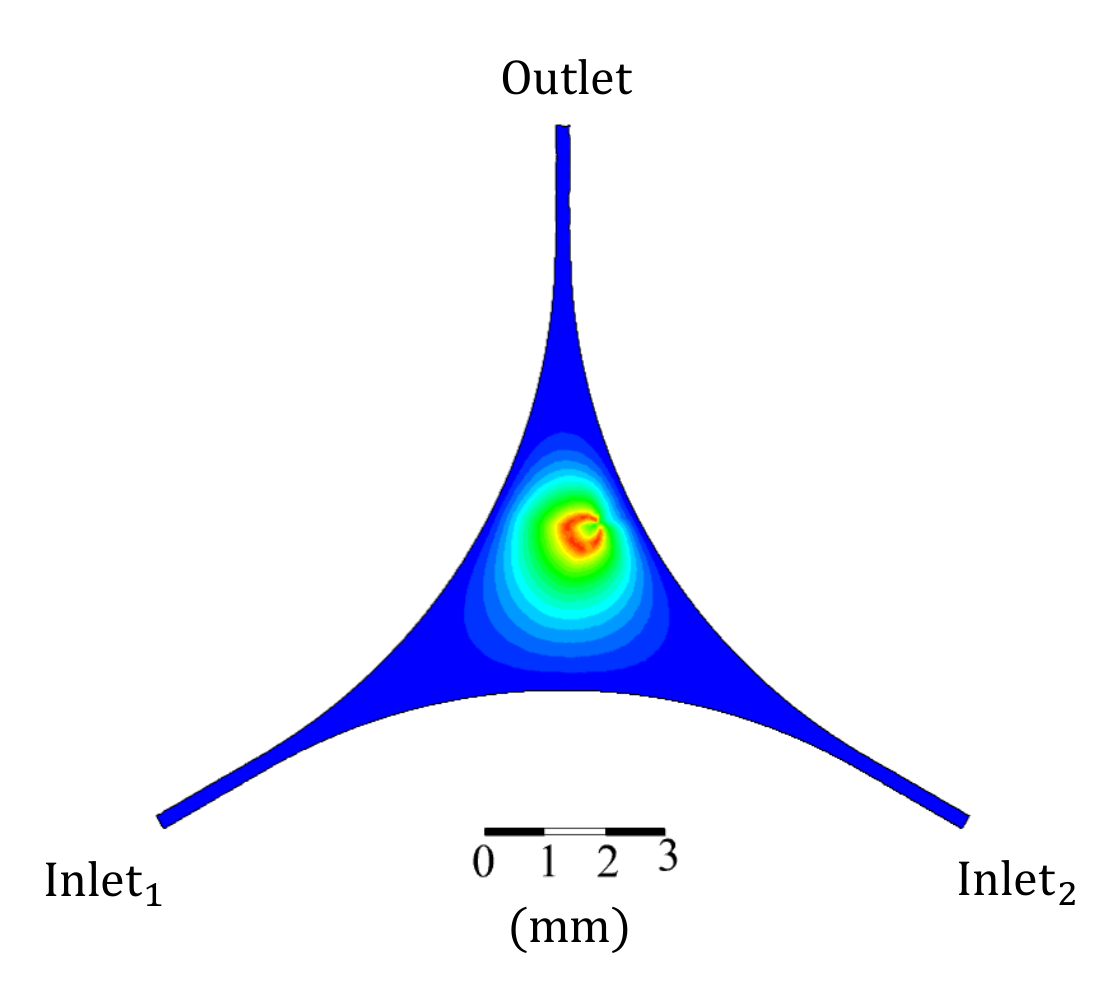}\par\smallskip
			\textbf{(d)}
		\end{minipage}
		\caption{Shear rosette verification for physiological flow conditions. (a) Streamlines in an internal carotid artery with an aneurysm, reproduced from \citet{Krishna2020}, with permission from Elsevier; selected points are indicated. (b) Comparison between the target shear rosette at point A and the computed (CFD) rosette. (c) Corresponding inlet velocity waveforms, $V_{n1}$ and $V_{n2}$, obtained from the analytical model. (d) Contour plot of anisotropy ratio, $AR$, using the same color scale as used in Figure~\ref{fig:AR_circle_ellipse}.}
		\label{fig:physiological_rosette}
	\end{figure}
	
	We next consider a physiological rosette obtained from flow in an internal carotid artery with an aneurysm, adapted from \citet{Krishna2020}, as shown in Figure~\ref{fig:physiological_rosette}(a). The streamline pattern is non-uniform, with localized regions of high curvature and recirculation due to vessel curvature and the presence of the aneurysm. At point A, the streamlines follow a curved, nearly helical path, indicating local variations in flow direction and magnitude, suggesting variations in the WSS in both magnitude and direction. The corresponding target rosette at point A (Figure~\ref{fig:physiological_rosette}(b)) is irregular and spreads unevenly in two directions, representing biaxial shear. Regardless of this complexity, the computed (CFD) rosette agrees closely with the target, confirming that the analytical model can reproduce realistic WSS temporal variations. The enclosed area of the computed rosette differs from that of the target rosette by $2.75\%$. The corresponding inlet velocity waveforms (Figure~\ref{fig:physiological_rosette}(c)) contain multiple peaks, which are required to reproduce the WSS variations at the TL, unlike earlier cases for circular and elliptical rosettes that had simple sinusoidal waveform variations. Supplementary Video~4 shows the time evolution of the WSS at the TL together with the corresponding inlet velocity waveforms over one cycle.
	
	The $AR$ metric distribution for the physiologically relevant case is shown in Figure~\ref{fig:physiological_rosette}(d). Compared to the circular case, the high-$AR$ region (strongly biaxial) remains near the TL but is slightly shifted and distorted; the biaxiality in flow conditions decreases away from the center. Thus, the shear direction changes in the TL region over the cycle with an unequal spread in different directions, which is consistent with the irregular rosette shape in Figure~\ref{fig:physiological_rosette}(b). Further, although the $AR$ values decrease away from the TL, rosettes remain irregular due to the complex inlet velocity variations (Figure~\ref{fig:physiological_rosette}(c)). The WSS magnitude and $AR$ values alone do not hence provide a complete description of the local shear environment; the shear rosette fully captures the temporal variations in both magnitude and direction of the local WSS vector.
	
	Overall, the analytical model can reproduce complex shear patterns beyond circular and elliptical rosette profiles through appropriately designed inlet waveforms. It hence provides a straightforward and predictive approach to reproducing physiologically relevant WSS histories in microfluidic devices for controlled \textit{in vitro} studies of cellular responses.

	\subsection{Geometric scaling}
	\label{sec:geometric_scaling}
	
	The device offers two complementary approaches to study cellular responses: at the TL where a prescribed shear rosette is generated, and at other device locations where different WSS conditions arise. The in-plane device dimensions may be changed to alter the physical area exposed to a given WSS condition, while keeping the channel height constant. We therefore examine geometrically similar devices to determine how dimensional changes alter the WSS field and anisotropy ratio distributions. We first derive the scaling relationships for WSS and $AR$, verify these for two computational cases, and then use the normalized $AR$ profile to determine an appropriate device size for specific experimental conditions.
	
	\subsubsection{Wall shear stress invariance}
	\label{sec:wss_invariance}
	
	We consider two geometrically similar small and large devices, denoted by the subscripts $s$ and $\ell$, respectively. The circumscribing radius $R_m$ is used as the characteristic in-plane length scale. Both devices have the same height $h$, fluid properties, and inlet-velocity histories. The velocity scale, $U_m$, is defined as the maximum velocity magnitude imposed at either device inlet over one flow cycle. $\mathrm{Re}_h=U_mh/\nu$ represents the maximum inlet Reynolds number for the given device height. Based on the present inlet conditions, $\mathrm{Re}_h\sim 1$. Specifically, its value is approximately $1.25$ for the circular rosette (Figure~\ref{fig:rosette_velo_circle}).\par

	The flow can be described using the Hele--Shaw approximation. As discussed in Section~\ref{sec:model}, viscous diffusion is sufficiently rapid to support a quasi-steady treatment. The corresponding conditions are
	\begin{equation}
	\frac{h}{R_m}\ll1,\qquad
	\frac{h}{R_m}\mathrm{Re}_h\ll1,\qquad
	t_\nu\sim\frac{(h/2)^2}{\nu}\ll T,
	\label{eq:scaling_conditions}
	\end{equation}
	where $T$ is the forcing period. Continuity and no penetration give $w/U_m=O(h/R_m)\ll1$. The remaining variables are nondimensionalized as
	\begin{equation}
		\begin{gathered}
			x^*=\frac{x}{R_m},\qquad
			y^*=\frac{y}{R_m},\qquad
			z^*=\frac{z}{h},\\
			u^*=\frac{u}{U_m},\qquad
			v^*=\frac{v}{U_m},\qquad
			p^*=\frac{p}{P_{\mathrm{ref}}},\qquad
			P_{\mathrm{ref}}=\frac{\mu U_mR_m}{h^2}.
		\end{gathered}
		\label{eq:scaling_variables}
	\end{equation}
	The pressure scale $P_{\mathrm{ref}}$ is obtained by substituting the dimensionless variables defined in Eq.~\eqref{eq:scaling_variables} into the in-plane momentum equations and balancing the pressure-gradient and viscous terms. Under the conditions in Eq.~\eqref{eq:scaling_conditions}, the dimensionless $x$- and $y$-momentum equations reduce to
	\begin{equation}
	\frac{\partial^2 u^*}{\partial z^{*2}}
	=\frac{\partial p^*}{\partial x^*},
	\qquad
	\frac{\partial^2 v^*}{\partial z^{*2}}
	=\frac{\partial p^*}{\partial y^*}.
	\label{eq:scaling_momentum}
	\end{equation}
	Integrating Eq.~\eqref{eq:scaling_momentum} and applying the no-slip conditions at $z^*=0$ and $1$ gives
	\begin{equation}
	u^*=\frac{1}{2}\frac{\partial p^*}{\partial x^*}z^*(z^*-1),
	\qquad
	v^*=\frac{1}{2}\frac{\partial p^*}{\partial y^*}z^*(z^*-1).
	\label{eq:scaling_velocity_profiles}
	\end{equation}
	
	Scaling each device with its corresponding $R_m$ maps the two devices onto the same normalized geometry. Equation~\eqref{eq:scaling_momentum} also has the same form for both devices and contains no explicit dependence on $R_m$. With the same inlet velocity history and outlet condition, the dimensionless velocity fields are therefore equal at corresponding normalized locations:
	\begin{equation}
	u_s^*= u_\ell^*,
	\qquad
	v_s^*= v_\ell^*.
	\label{eq:scaling_velocity_similarity}
	\end{equation}
	For $0<z^*<1$, rearranging Eq.~\eqref{eq:scaling_velocity_profiles} and using
	Eq.~\eqref{eq:scaling_velocity_similarity} gives
	\begin{align}
	\left(\frac{\partial p^*}{\partial x^*}\right)_{s}
	&=\frac{2u_s^*}{z^{*2}-z^*}
	=\frac{2u_\ell^*}{z^{*2}-z^*}
	=\left(\frac{\partial p^*}{\partial x^*}\right)_{\ell},
	\notag\\
	\left(\frac{\partial p^*}{\partial y^*}\right)_{s}
	&=\frac{2v_s^*}{z^{*2}-z^*}
	=\frac{2v_\ell^*}{z^{*2}-z^*}
	=\left(\frac{\partial p^*}{\partial y^*}\right)_{\ell}.
	\label{eq:scaling_pressure_gradient_similarity}
	\end{align}
	Thus, the normalized pressure-gradient components are equal at
	corresponding normalized locations. The pressure scale changes as
	$P_{\mathrm{ref}}\propto R_m$, thereby accounting for the different physical
	sizes of the devices.
	
	At the lower wall, differentiating Eq.~\eqref{eq:scaling_velocity_profiles}
	and using
	$\boldsymbol{\tau}=\left.\mu\,\partial\boldsymbol{u}/\partial z\right|_{z=0}$
	gives
	\begin{equation}
	\tau_x=-\frac{\tau_{\mathrm{ref}}}{2}
	\frac{\partial p^*}{\partial x^*},
	\qquad
	\tau_y=-\frac{\tau_{\mathrm{ref}}}{2}
	\frac{\partial p^*}{\partial y^*},
	\qquad
	\tau_{\mathrm{ref}}=\frac{\mu U_m}{h}.
	\label{eq:scaling_wss}
	\end{equation}
	Since $\mu$, $U_m$, and $h$ are unchanged,
	$\tau_{\mathrm{ref},s}=\tau_{\mathrm{ref},\ell}$. Substitution of
	Eq.~\eqref{eq:scaling_pressure_gradient_similarity} into
	Eq.~\eqref{eq:scaling_wss} then gives
	\begin{align}
	(\tau_x)_s
	&=-\frac{\tau_{\mathrm{ref}}}{2}
	\left(\frac{\partial p^*}{\partial x^*}\right)_{s}
	=-\frac{\tau_{\mathrm{ref}}}{2}
	\left(\frac{\partial p^*}{\partial x^*}\right)_{\ell}
	=(\tau_x)_\ell,
	\notag\\
	(\tau_y)_s
	&=-\frac{\tau_{\mathrm{ref}}}{2}
	\left(\frac{\partial p^*}{\partial y^*}\right)_{s}
	=-\frac{\tau_{\mathrm{ref}}}{2}
	\left(\frac{\partial p^*}{\partial y^*}\right)_{\ell}
	=(\tau_y)_\ell.
	\label{eq:scaling_shear_similarity}
	\end{align}
	Thus, the WSS components, $\mathrm{WSS}_x(t)=\tau_x(t)$ and $\mathrm{WSS}_y(t)=\tau_y(t)$, remain the same at corresponding normalized locations. The two devices therefore produce the same WSS rosettes and anisotropy ratios at corresponding normalized locations:
	\begin{equation}
	\boxed{
		AR_s\!\left(\frac{R}{R_{m,s}}\right)
		=
		AR_\ell\!\left(\frac{R}{R_{m,\ell}}\right)
	}.
	\label{eq:scaling_ar_collapse}
	\end{equation}

	\subsubsection{Computational verification of geometric scaling}
	\label{sec:scaling_verification}
	
	We examine the predicted scaling using two geometrically similar devices with circumscribing diameters of $50~\mathrm{mm}$ and $15.5~\mathrm{mm}$, while keeping the channel height unchanged. In both cases, the same inlet-velocity program for the circular shear rosette of magnitude $1~\mathrm{Pa}$, given by Eq.~\eqref{eq:circular_rosette}, was applied.
	
	\begin{figure}[t]
		\centering
		\begin{minipage}[b]{0.45\textwidth}
			\centering
			\includegraphics[width=\textwidth]{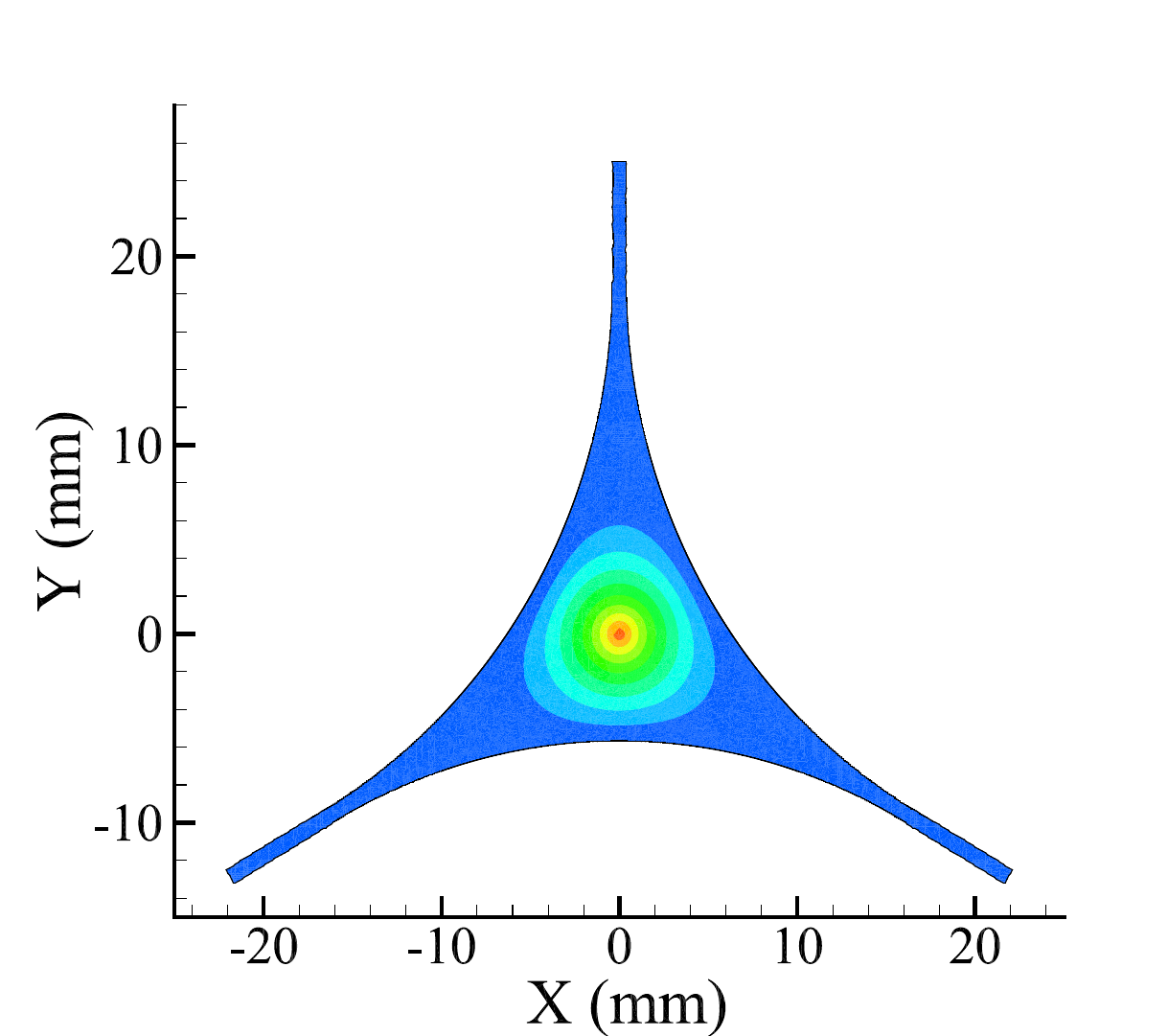}\par\smallskip
			\textbf{(a)}
		\end{minipage}\hfill
		\begin{minipage}[b]{0.45\textwidth}
			\centering
			\includegraphics[width=\textwidth]{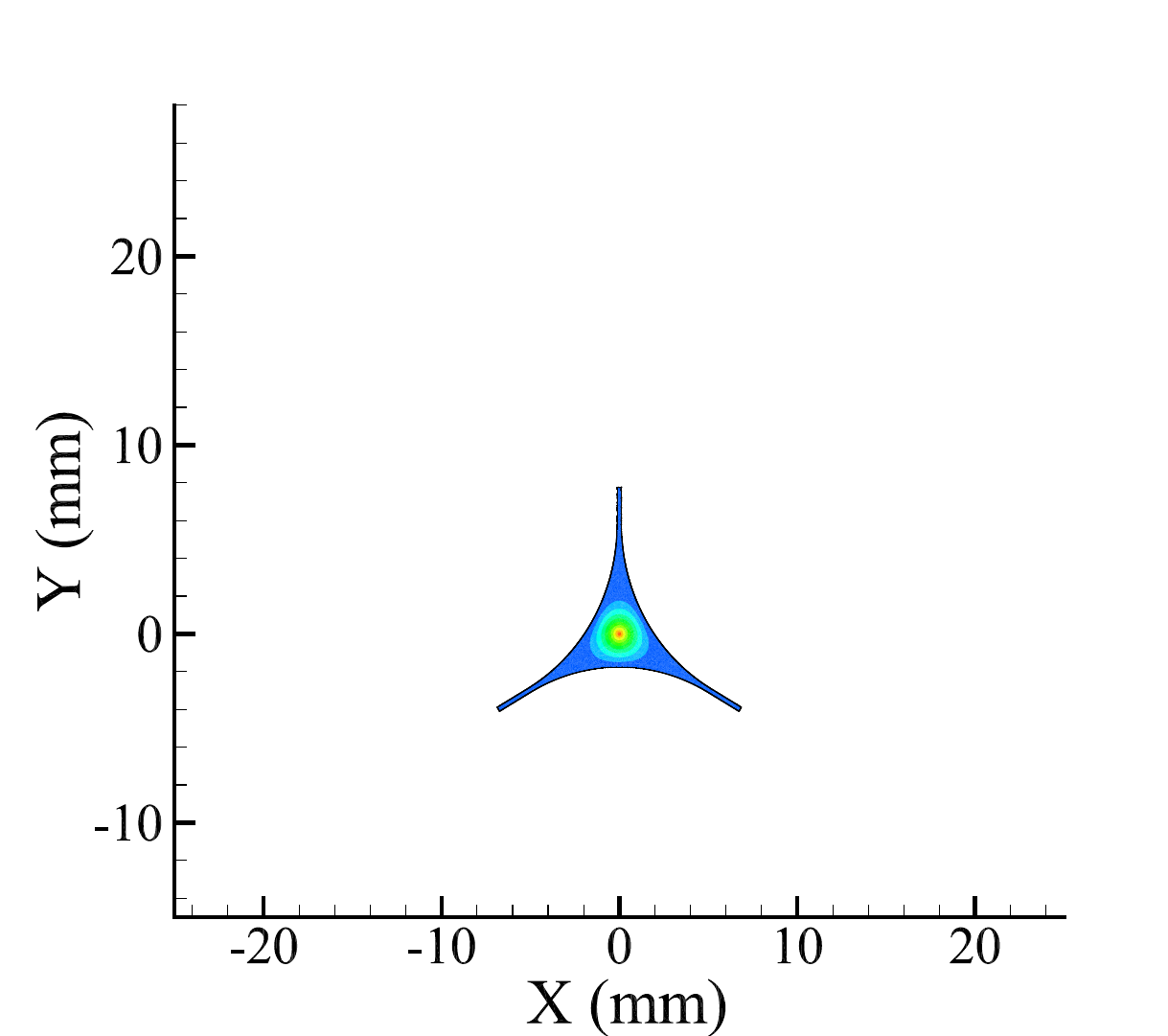}\par\smallskip
			\textbf{(b)}
		\end{minipage}
		
		\medskip
		
		\begin{minipage}[b]{0.45\textwidth}
			\centering
			\includegraphics[width=\textwidth]{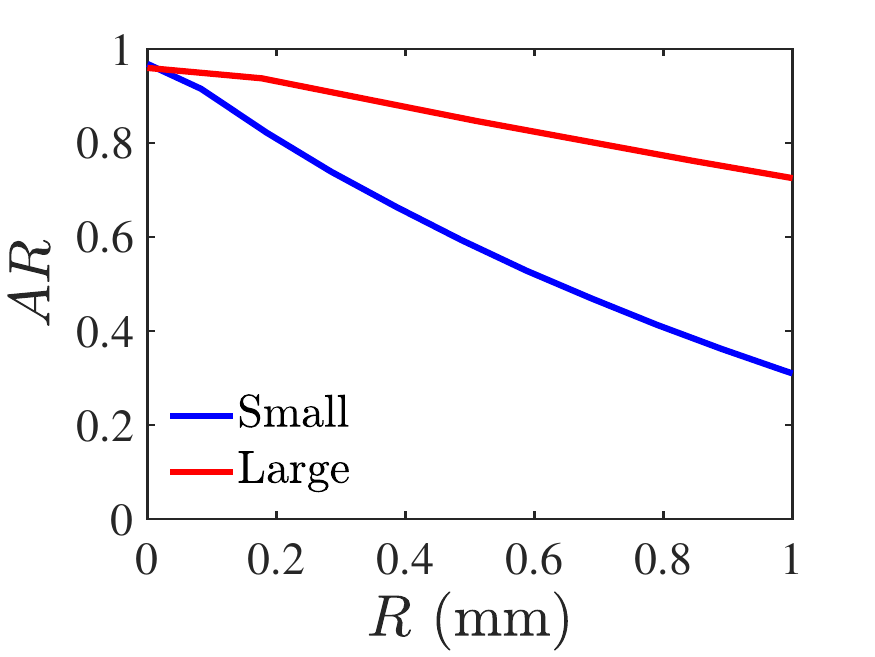}\par\smallskip
			\textbf{(c)}
		\end{minipage}\hfill
		\begin{minipage}[b]{0.45\textwidth}
			\centering
			\includegraphics[width=\textwidth]{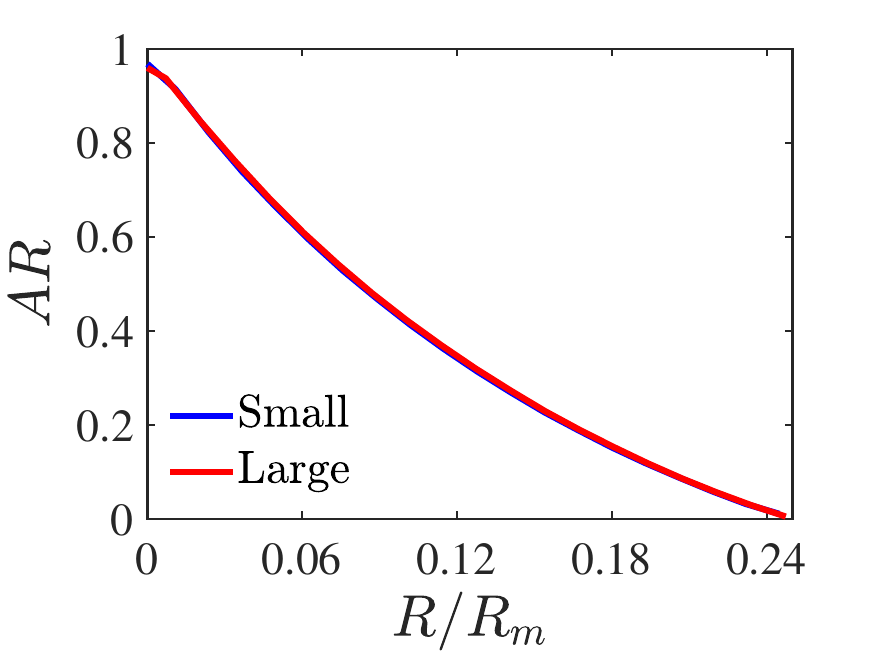}\par\smallskip
			\textbf{(d)}
		\end{minipage}
		
		\caption{Geometric scaling of the lambda device for the circular shear rosette of magnitude $1~\mathrm{Pa}$: $AR$ contours for (a) the large device with circumscribing diameter $50~\mathrm{mm}$ and (b) the small device with circumscribing diameter $15.5~\mathrm{mm}$; variation of $AR$ along the horizontal line from the centroid with (c) physical radius $R$ over the range $0$--$1~\mathrm{mm}$ and (d) normalized radius $R/R_m$, where $R_m$ is the circumscribing radius.}
		\label{fig:geom_scaling}
	\end{figure}
	
	The $AR$ distributions for the two devices are shown in Figure~\ref{fig:geom_scaling}(a) and (b). The contours show similar patterns, with the highest $AR$ near the centroid and decreasing values toward the arms. Figure~\ref{fig:geom_scaling}(c) shows the variation of $AR$ with physical radius over the range $0\leq R\leq1~\mathrm{mm}$. Over the same physical distance, $AR$ decreases more rapidly in the smaller device, showing that the spatial variation occurs over a smaller region.
	
	Figure~\ref{fig:geom_scaling}(d) shows $AR$ as a function of the normalized radius $R/R_m$. The two curves closely collapse onto each other, thereby verifying the $AR$ invariance predicted by Eq.~\eqref{eq:scaling_ar_collapse}. Thus, the same WSS rosette and $AR$ distribution are obtained at corresponding normalized locations. The inlet-velocity program from the analytical model can therefore be applied across geometrically similar device sizes, provided the channel height remains fixed.
	
	Changing the device size enables the study of how cells respond to different spatial WSS gradients for a prescribed shear rosette. At corresponding geometrically similar locations, such as $L_2$ in Figure~\ref{fig:Rosette_V_H_L_circle}(a), the shear rosette remains identical in both devices. However, the spatial WSS gradients scale as $1/R_m$ and are therefore larger in the smaller device, as seen by the more rapid decrease in $AR$ in Figure~\ref{fig:geom_scaling}(c). Consequently, the spatial WSS gradients along the $x$ and $y$ directions are approximately $3.2$ times larger in the smaller device than in the larger device.
	
	\subsubsection{Design of the cell-exposure region}
	\label{sec:cell_exposure_design}
	\begin{figure}[t]
		\centering
		\begin{minipage}[t]{0.45\textwidth}
			\centering
			\includegraphics[width=\textwidth]{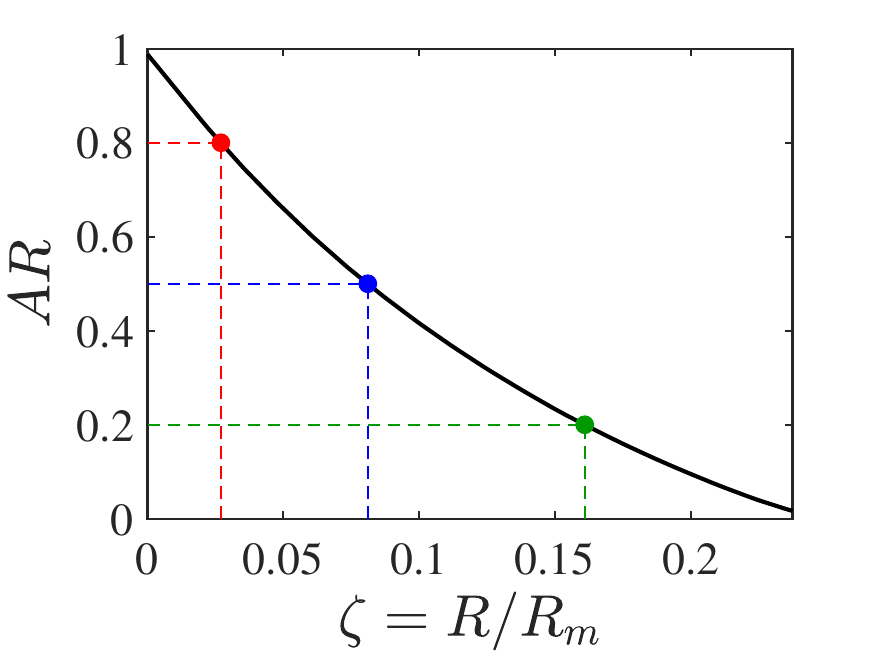}
			\\[2pt](a)
		\end{minipage}
		\hspace{0.03\textwidth}
		\begin{minipage}[t]{0.45\textwidth}
			\centering
			\includegraphics[width=\textwidth]{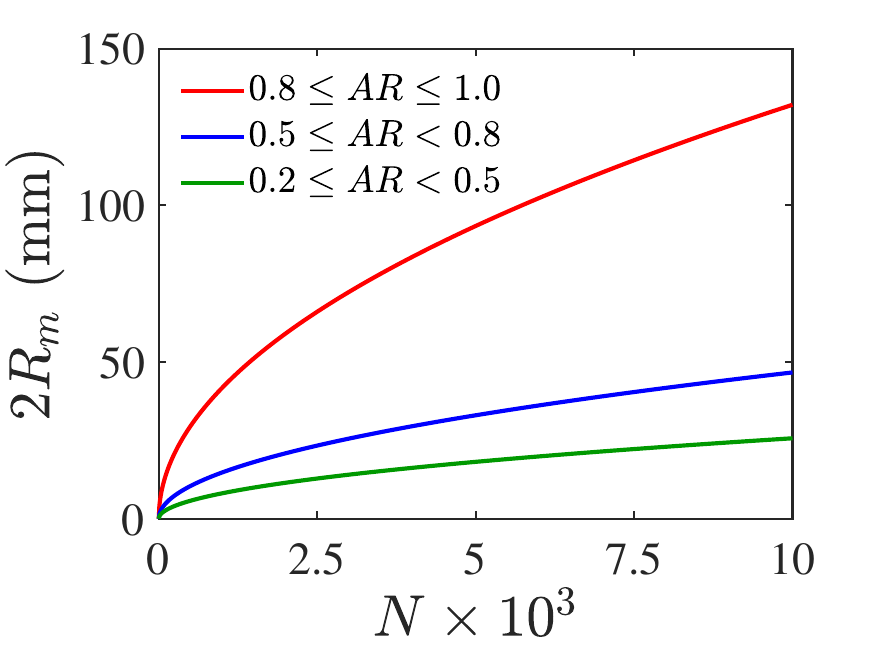}
			\\[2pt](b)
		\end{minipage}
		\caption{Selection of device size based on the $AR$ profile. (a) Variation
			of $AR$ with normalized radius and the limits of the selected $AR$ ranges.
			(b) Device diameter required to accommodate a specified number of cells
			within each $AR$ range, assuming an average cell area of
			$1000~\mu\mathrm{m}^2$.}
		\label{fig:cell_design}
	\end{figure}
	The $AR$ profiles shown in Figure~\ref{fig:geom_scaling}(d) can also be used to determine the device size required to expose a specified number of cells to a selected $AR$ range. The normalized radial position is defined as
	\begin{equation}
	\zeta=\frac{R}{R_m},
	\label{eq:design_zeta}
	\end{equation}
	where $R$ is measured from the device centroid. Since the two profiles collapse closely, their $AR$ values are averaged at corresponding values of $\zeta$. As shown in
	Figure~\ref{fig:cell_design}(a), the selected $AR$ limits occur at
	\begin{equation}
	\zeta_{0.8}\simeq0.0274,
	\qquad
	\zeta_{0.5}\simeq0.0823,
	\qquad
	\zeta_{0.2}\simeq0.1634,
	\label{eq:design_zeta_values}
	\end{equation}
	where $\zeta_a$ denotes the normalized radial location at which $AR=a$; for example, $\zeta_{0.8}$ is the location where $AR=0.8$. These limits define a central region with $0.8\leq AR\leq1.0$ and two annular regions	with $0.5\leq AR<0.8$ and $0.2\leq AR<0.5$.
	
	The $AR$ contours near the centroid are approximately circular. For a region
	bounded by the normalized radii $\zeta_{\mathrm{in}}$ and
	$\zeta_{\mathrm{out}}$, the available exposure area is therefore
	\begin{equation}
	A_{\mathrm{exp}}
	\simeq
	\pi R_m^2
	\left(\zeta_{\mathrm{out}}^2-\zeta_{\mathrm{in}}^2\right).
	\label{eq:design_exposure_area}
	\end{equation}
	For the central circular region, $\zeta_{\mathrm{in}}=0$ and
	$\zeta_{\mathrm{out}}=\zeta_{0.8}$. For the two annular regions, the inner and outer normalized radii are $(\zeta_{\mathrm{in}},\zeta_{\mathrm{out}})=(\zeta_{0.8},\zeta_{0.5})$ and $(\zeta_{0.5},\zeta_{0.2})$, respectively.
	
	Taking the average endothelial-cell dimensions as $20\times50~\mu\mathrm{m}^2$ reported by \citet{Jaffe1987}, the cell area is $A_{\mathrm{cell}}=1000~\mu\mathrm{m}^2$, and the number of cells in a confluent monolayer is
	\begin{equation}
	N\simeq\frac{A_{\mathrm{exp}}}{A_{\mathrm{cell}}}.
	\label{eq:design_cell_count}
	\end{equation}
	Combining Eqs.~\eqref{eq:design_exposure_area} and
	\eqref{eq:design_cell_count} gives the required circumscribing diameter:
	\begin{equation}
	2R_m
	\simeq
	2\sqrt{
		\frac{N A_{\mathrm{cell}}}
		{\pi\left(\zeta_{\mathrm{out}}^2-
			\zeta_{\mathrm{in}}^2\right)}
	}.
	\label{eq:design_required_diameter}
	\end{equation}
	Figure~\ref{fig:cell_design}(b) shows this relation for the three $AR$ ranges. For a given number of cells, the $0.8\leq AR\leq1.0$ range requires the largest device because it occupies the smallest normalized area. In the smaller and larger devices, this range covers regions with diameters of approximately $0.425~\mathrm{mm}$ and $1.37~\mathrm{mm}$, which can accommodate approximately $140$ and $1470$ cells, respectively. Thus, the desired $AR$ range and cell count determine the required device size. A second experiment to study the influence of spatial WSS gradients on cellular responses is also feasible in the device. If larger gradients are required, then correspondingly devices with smaller lateral dimensions may be chosen.
	
\section{Concluding remarks}
\label{sec:conclusion}

Arterial WSS is inherently biaxial and unsteady in curved regions and at bifurcations, varying in both magnitude and direction. These variations are central to endothelial mechanobiological responses to disturbed flow. Such responses can contribute to cellular dysfunction and the progression of diseases like atherosclerosis, thrombosis, and aneurysms. An \textit{in vitro} platform that enables the controlled generation and systematic investigation of disturbed flow conditions on endothelial monolayers is therefore essential for experimentally elucidating the cellular signaling mechanisms underlying responses to complex flow environments. Such a platform provides a means to isolate and study the effects of specific flow characteristics on cellular behaviors, thereby advancing our understanding of flow-mediated dysfunction and facilitating the development of therapeutic strategies tailored to individual patients.\par

The time-varying WSS experienced by endothelial cells at a given location is captured by the shear rosette, which traces how the local shear vector varies in magnitude and direction over one cycle. Here, we introduce a lambda-shaped microfluidic device that enables the prescription and reproduction of an arbitrary shear rosette at the device centroid, designated as the test location (TL), for controlled in vitro studies of endothelial responses. The device comprises two inlet arms and a third arm that acts as the outlet. By prescribing the time-dependent flow rates through the two inlets using an analytical method, we establish a direct and deterministic means of generating the desired shear rosette at the TL.\par

The analytical model formulates the flow inputs to the inlets as an inverse problem: a target shear rosette is prescribed, and the corresponding inlet velocities are determined directly from Eqs.~\eqref{eq:inlet_param}, \eqref{eq:eta_relation}, and \eqref{eq:v0_relation}. This establishes an explicit mapping between the desired WSS components and the required inlet velocities. Three-dimensional simulations using these predicted velocities reproduce the target centroidal rosettes with close agreement for circular, elliptical, and physiologically relevant cases. The model thus provides a simple, predictive route to generating prescribed time-varying biaxial shear in the lambda device.\par

Two distinct experimental approaches are possible with the lambda device. In the first, cells located at the TL are exposed to a prescribed WSS rosette. Within approximately five cell lengths of the TL, variations in WSS magnitude are negligible, ensuring that cells are subjected to the same prescribed shear milieu. In the second approach, cells at the other device locations are exposed to spatially varying WSS conditions and gradients. To characterize these local shear environments, we use the anisotropy ratio ($AR$) as a measure of the biaxial spread of the shear rosette. A geometric scaling analysis provides a framework for selecting the device dimensions to suit these two experimental approaches. For geometrically similar devices with identical heights, fluid properties, and inlet-velocity histories, the WSS components and $AR$ remain invariant at corresponding normalized locations. This prediction is confirmed computationally for devices with circumscribing diameters of $15.5~\mathrm{mm}$ and $50~\mathrm{mm}$. Furthermore, the normalized $AR$ profile provides a means to determine the device dimensions required to expose a specified number of cells to a desired $AR$ range.\par

Overall, the lambda device provides a versatile platform for generating controlled, spatially and temporally varying biaxial shear environments. Its ability to reproduce prescribed shear rosettes, including physiologically relevant WSS histories, provides a means to systematically investigate endothelial responses to complex arterial flow conditions representative of those seen in arterial circulation using \textit{in vitro} platforms that have not been possible to date.
	
\section*{Supplementary Material}

Supplementary Video~1 shows the evolution of the inlet velocity waveforms and corresponding shear rosette for the circular case with a magnitude of $1~\mathrm{Pa}$. Supplementary Videos~2 and 3 show the corresponding evolution of the streamlines and WSS magnitude, respectively. Supplementary Video~4 shows the evolution of the inlet velocity waveforms and corresponding shear rosette for the physiological case extracted from arterial flow.

\begin{acknowledgments}
	
	This work was supported by the Department of Biotechnology (DBT), Ministry of Science and Technology, India, under Grant Agreement No. BT/PR48494/MED/32/866/2023 awarded to N.G. and J.H.A., and by the PRAMAN-MEITY (P04) grant.
	
\end{acknowledgments}

\section*{Author Declarations}

\subsection*{Conflict of Interest}

The device and methodology described in this manuscript are covered by Indian Patent No.~501330, and a corresponding US patent application has been filed (Application No.~18/617,382). The authors declare no other competing interests.

\subsection*{Author Contributions}

\textbf{Suyog Mahulkar:} Methodology, Investigation, Formal analysis, Software, Validation, Visualization, Writing – original draft, Writing – review \& editing.
\textbf{Vamsi Krishna Chinta:} Conceptualization (initial), Methodology (initial), Investigation (initial).
\textbf{Namrata Gundiah:} Conceptualization, Methodology, Investigation, Data curation, Funding acquisition, Project Administration, Supervision, Resources, Writing – review \& editing.
\textbf{Jaywant H. Arakeri:} Conceptualization, Methodology, Investigation, Funding acquisition, Project Administration, Supervision, Resources, Writing – review \& editing.

\section*{Data Availability Statement}

The data that support the findings of this study are available from the corresponding author upon reasonable request.

\bibliography{lambda}

\end{document}